\documentclass[10pt,conference]{IEEEtran}
\usepackage{cite}
\usepackage{amsmath,amssymb,amsfonts}
\usepackage{algorithmic}
\usepackage{graphicx}
\usepackage{textcomp}
\usepackage{xcolor}
\usepackage[hyphens]{url}
\usepackage{fancyhdr}
\usepackage{hyperref}

\usepackage{xspace}
\usepackage{hhline}
\usepackage{makecell}
\usepackage[utf8]{inputenc}
\usepackage{kotex} 
\usepackage{tcolorbox}
\usepackage{lipsum}
\usepackage{xfrac}
\usepackage{booktabs}
\usepackage{enumitem}
\usepackage{color,soul}
\usepackage{comment}
\usepackage{fancybox}
\usepackage{multirow}
\usepackage{balance}
\usepackage{adjustbox}
\usepackage[table]{xcolor}
\usepackage[absolute,showboxes]{textpos}

\newcommand{\rome}{$\texttt{RoMe}$\xspace}
\newcommand{\name}{$\texttt{VG-HBM}$\xspace}
\newcommand{\isorome}{$\texttt{Iso-RoMe}$\xspace}
\newcommand{\isoname}{$\texttt{Iso-VG}$\xspace}

\newcommand{\cghbm}{$\texttt{CG-HBM}$\xspace}
\newcommand{\schbm}{$\texttt{SC-HBM}$\xspace}
\newcommand{\fgrome}{$\texttt{FG-RoMe}$\xspace}
\newcommand{\cihbm}{$\texttt{CI-HBM}$\xspace}

\newcommand{\rdrow}{$RD_{\mathrm{row}}$\xspace}
\newcommand{\wrrow}{$WR_{\mathrm{row}}$\xspace}
\newcommand{\rdcol}{$RD_{\mathrm{col}}$\xspace}
\newcommand{\wrcol}{$WR_{\mathrm{col}}$\xspace}

\newcommand{\fcattn}{$\texttt{FC}_\texttt{attn}$\xspace}

\newcommand{\ncol}{$N_{\mathrm{col}}$\xspace}

\newcommand{\trc}{$\texttt{tRC}$\xspace}
\newcommand{\trcd}{$\texttt{tRCD}$\xspace}

\newcommand{\tccdl}{$\texttt{tCCDL}$\xspace}
\newcommand{\tccds}{$\texttt{tCCDS}$\xspace}

\newcommand{\trrd}{$\texttt{tRRD}$\xspace}
\newcommand{\tras}{$\texttt{tRAS}$\xspace}
\newcommand{\trp}{$\texttt{tRP}$\xspace}

\newcommand{\trfcab}{$\texttt{tRFCab}$\xspace}

\newcommand{\trefipb}{$\texttt{tREFIpb}$\xspace}

\newcommand{\trtp}{$\texttt{tRTP}$\xspace}
\newcommand{\twr}{$\texttt{tWR}$\xspace}

\newcommand{\tck}{$\texttt{tCK}$\xspace}

\newcommand{\twl}{$\texttt{WL}$}

\newcommand{\actcmd}{$\texttt{ACT}$\xspace}
\newcommand{\precmd}{$\texttt{PRE}$\xspace}
\newcommand{\rdcmd}{$\texttt{RD}$\xspace}
\newcommand{\wrcmd}{$\texttt{WR}$\xspace}

\newcommand{\refcmd}{$\texttt{REF}$\xspace}
\newcommand{\refpb}{$\texttt{REFpb}$\xspace}
\newcommand{\refab}{$\texttt{REFab}$\xspace}
\newcommand{\cascmd}{$\texttt{CAS}$\xspace}

\newcommand{\ie}{\textit{i.e.}\xspace}
\newcommand{\eg}{\textit{e.g.}\xspace}

\newcommand*{\Scale}[2][4]{\scalebox{#1}{$#2$}}

\definecolor{revcolor}{RGB}{2, 107, 213}

\definecolor{of0}{HTML}{FFFFFF}  
\definecolor{of1}{HTML}{FCEBEB}  
\definecolor{of2}{HTML}{F7C1C1}  
\definecolor{of3}{HTML}{F09595}  
\definecolor{of4}{HTML}{ED7C7B}  
\definecolor{of5}{HTML}{E24B4A}  

\newcommand{\hpcayear}{2027}

\newcommand{\hpcasubmissionnumber}{NaN}
\title{VG-HBM: A Variable-Granularity High Bandwidth Memory for Heterogeneous Spatial Locality}

\def\hpcacameraready{} 
\newcommand\hpcaauthors{Seungmin Baek, Hwayong Nam, Jumin Kim, and Jung Ho Ahn}
\newcommand\hpcaaffiliation{Seoul National University}
\newcommand\hpcaemail{\{qortmdalss, nhy4916, tkfkaskan1, gajh\}@snu.ac.kr}

\author{
  \ifdefined\hpcacameraready
    \IEEEauthorblockN{\hpcaauthors{}}
      \IEEEauthorblockA{
        \hpcaaffiliation{} \\
        \hpcaemail{}
      }
  \else
    \IEEEauthorblockN{\normalsize{HPCA \hpcayear{} Submission
      \textbf{\#\hpcasubmissionnumber{}}} \\
      \IEEEauthorblockA{
        Confidential Draft \\
        Do NOT Distribute!!
      }
    }
  \fi 
}

\fancypagestyle{camerareadyfirstpage}{%
  \fancyhead{}
  
  \fancyhead[C]{
    \ifdefined\aeopen
    \parbox[][12mm][t]{13.5cm}{\hpcayear{} IEEE International Symposium on High-Performance Computer Architecture (HPCA)}    
    \else
      \ifdefined\aereviewed
      \parbox[][12mm][t]{13.5cm}{\hpcayear{} IEEE International Symposium on High-Performance Computer Architecture (HPCA)}
      \else
      \ifdefined\aereproduced
      \parbox[][12mm][t]{13.5cm}{\hpcayear{} IEEE International Symposium on High-Performance Computer Architecture (HPCA)}
      \else
      \parbox[][0mm][t]{13.5cm}{\hpcayear{} IEEE International Symposium on High-Performance Computer Architecture (HPCA)}
    \fi 
    \fi 
    \fi 
    \ifdefined\aeopen 
      \includegraphics[width=12mm,height=12mm]{ae-badges/open-research-objects.pdf}
    \fi 
    \ifdefined\aereviewed
      \includegraphics[width=12mm,height=12mm]{ae-badges/research-objects-reviewed.pdf}
    \fi 
    \ifdefined\aereproduced
      \includegraphics[width=12mm,height=12mm]{ae-badges/results-reproduced.pdf}
    \fi
  }
  \fancyfoot[C]{}
}
\TPMargin{5pt}

\newcommand{\copyrightstatement}{
    \begin{textblock}{0.84}(0.08,0.93)    
         \noindent
         \footnotesize
         \textcopyright\ 2026 IEEE. Personal use of this material is permitted. Permission from IEEE must be obtained for all other uses, in any current or future media, including reprinting/republishing this material for advertising or promotional purposes, creating new collective works, for resale or redistribution to servers or lists, or reuse of any copyrighted component of this work in other works.
    \end{textblock}
}

\begin{document}
\copyrightstatement
\maketitle

\ifdefined\hpcacameraready 
  \pagestyle{plain}
\else
  \thispagestyle{plain}
  \pagestyle{plain}
\fi

\newcommand{\hpcaheight}{0mm}
\ifdefined\eaopen
\renewcommand{\hpcaheight}{12mm}
\fi


\begin{abstract}

Contemporary large language models (LLMs) exhibit heterogeneous memory access patterns: bulk sequential transfers for model weights and variable, sparse accesses for key-value cache under emerging \emph{sparse attention} mechanisms.
This hybrid spatial locality exposes a fundamental drawback in fixed-granularity memory interfaces.
Fine-grained interfaces (\eg, conventional HBM) incur high command/address (C/A) overhead and scheduling complexity during bulk transfers.
By contrast, recent coarse-grained, row-level memory systems (\eg, \rome) suffer from data overfetch and energy waste as spatial locality deteriorates.

To break this trade-off, we propose \name, a variable-granularity HBM architecture that combines column-level selectivity with a compact row-level command abstraction.
\name dynamically chooses between full-row and range-based column-level accesses, scaling the transfer size from 128\,B to 4\,KB to match workload locality.
This design nearly eliminates data overfetch during sparse accesses while preserving \rome's low C/A pin budget and expanded peak bandwidth.
Across DeepSeek-V3.2 and Llama~4 with token-, page-, and window-level sparse attention, \name improves end-to-end decode performance by 8.7--14.1\% over an HBM4 baseline system while maintaining baseline-equivalent memory energy.
While \rome's performance gain drops to 0.5\% and its memory energy consumption rises by 14.3\% under token-sparse attention, \name achieves robust speedups and significant energy--delay-product reductions across all locality regimes with less than 0.1\% logic-die area overhead.

\end{abstract}
\section{Introduction}
\label{sec:1_introduction}

As context lengths grow in large language models (LLMs), the inference bottleneck increasingly shifts to key-value ($KV$) cache accesses in the attention layer~\cite{mlsys-2023-inference-bottleneck, sosp-2023-pagedattn, neurips-2024-minicache, acl-2024-layer, nips-2023-h2o, emnlp-2023-gqa, icml-2023-flexgen}.
To make long-context inference tractable, modern LLMs aggressively adopt sparse attention mechanisms that read only selected portions of the $KV$ cache~\cite{iclr-2024-streamingllm,icml-2024-quest,icml-2024-sparq,arxiv-2025-rocketkv,iclr-2025-duo,arxiv-2024-fastgen,nips-2023-scissor,arxiv-2025-phkv,arxiv-2024-tidal,arxiv-2024-snapkv,neurips-2024-arkvale}.
While these optimizations reduce the total volume of data moved, they fundamentally alter the memory access pattern itself.
LLM inference is no longer dominated solely by massive, sequential weight transfers; instead, it exhibits a hybrid spatial access pattern in which bulk sequential accesses coexist with structured, sparse $KV$-cache accesses that span a spectrum from contiguous windows to scattered tokens.

This hybrid behavior exposes a critical limitation in existing memory systems: \emph{their strict reliance on a fixed access granularity}.
High Bandwidth Memory (HBM) systems use a fixed access granularity of 32\,B access granularity~\cite{jedec-2013-hbm,jedec-2018-hbm2,jedec-2022-hbm3,jedec-2025-hbm4}.
This minimizes overfetch for irregular traffic; however, it forces megabyte-scale weight transfers to be fragmented into thousands of 32\,B transactions, requiring a wide command/address (C/A) pins and complicate scheduling.
To circumvent this, prior work proposed \rome~\cite{hpca-2026-rome}, which shifts to coarse-grained, row-level access (RLA).
By fetching an entire DRAM row per RLA command, \rome reduces C/A pin overhead to enable channel expansion.
However, \rome's rigid coarse granularity becomes a liability under emerging sparse attention.
When an access touches only a small fragment of a DRAM row, full-row transfers result in severe data overfetch, wasting memory bandwidth and inflating energy consumption.

The crux of the problem is that fixed-granularity interfaces, whether fine or coarse, cannot efficiently serve the full locality spectrum of modern LLMs.
A systematic exploration of the intermediate fixed-granularity design space (\S\ref{sec:4_motivation2})---including coarse-grained HBM, shared C/A HBM, and fine-grained \rome---reveals that all fixed-granularity alternatives experience these trade-offs: coarse-grained accesses can overfetch under sparse accesses, whereas fine-grained accesses require a higher command rate for contiguous data transfers, limiting channel expansion.

We propose \name (\textbf{V}ariable-\textbf{G}ranularity \textbf{HBM}), a memory architecture that combines column-level selectivity with a compact row-level command interface.
\name pairs full-row accesses for bulk transfers with range-based column-level access (CLA).
By specifying start and end column indices in a single compact command, \name dynamically scales the access granularity from 128\,B to 4\,KB.
This design nearly eliminates overfetch under sparse accesses while retaining a minimal 2-pin C/A interface per channel and increasing peak bandwidth to 1.16$\times$ the HBM4 baseline via a 37-channel cube configuration.

We evaluate \name against HBM4 and \rome using DeepSeek-V3.2~\cite{arxiv-2025-deepseekv3.2} and Llama 4 Maverick~\cite{2025-llama4} across token-level, page-level, and sliding-window sparse attention.
\name improves end-to-end decode performance by 8.7--14.1\% over an HBM4 baseline system.
\name's performance gain over \rome increases from 0\% under sliding-window attention to 3.5\% under page-level selection and 13.6\% under token-level selection.
Across the evaluated workloads, \name maintains near-zero overfetch and dynamic memory energy comparable to the HBM4 baseline, with less than 0.1\% logic-die area overhead.

The key contributions of this paper are as follows:

\begin{itemize}[nolistsep]

\item \textbf{Identifying fixed-granularity limitations}: We show that fixed-granularity memory systems are fundamentally ill-suited for the hybrid, locality-varying access patterns of modern LLM inference.

\item \textbf{Fixed-granularity design exploration:} We systematically explore intermediate fixed-granularity designs between conventional HBM and row-level access, illustrating why fixed transfer sizes fail to resolve the overfetch-bandwidth dilemma.

\item \textbf{Variable-granularity architecture:} We devise \name, a memory system that supports dynamic 128\,B to 4\,KB transfers via range-based column selectivity while fitting within an aggressive 2-pin C/A interface through logic-die command generation.

\item \textbf{Evaluation across locality regimes:} We demonstrate that \name delivers robust speedups (8.7--14.1\%), nearly eliminates memory overfetch, and improves energy efficiency across token-, page-, and window-level sparse attention mechanisms.

\end{itemize}

\section{Memory systems for LLMs}
\label{sec:2_background}

\subsection{High Bandwidth Memory (HBM)}
\label{subsec:2_1_hbm}

HBM is the standard memory solution for modern AI accelerators due to its immense bandwidth capabilities~\cite{nvidia-h100,isca-2023-tpuv4}.
An HBM cube comprises multiple DRAM dies 3D-stacked atop a logic die, interconnected via through-silicon vias (TSVs).
Under the latest HBM4 specification, each cube supports up to four stack identifiers (SIDs)---each representing a group of four DRAM dies---and provides 32 independent channels.
Each channel selects one SID at a time to access the corresponding DRAM dies and is further split into two pseudo channels (PCs).

\begin{figure}[!tb]
  \center
  \includegraphics[width=0.98\columnwidth]{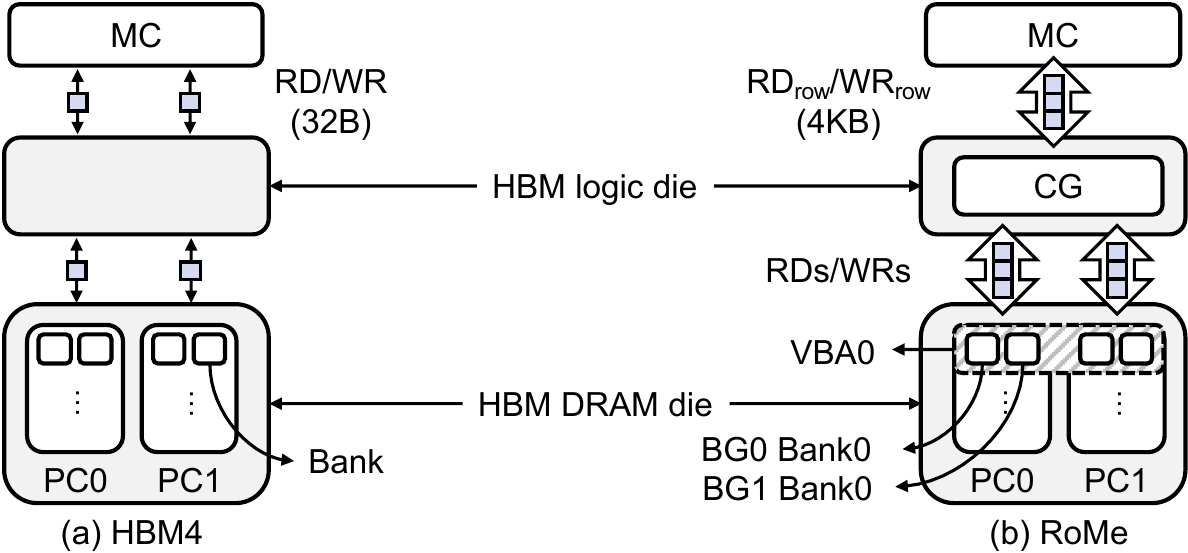}
  \vspace{-0.05in}
  \caption{Overview of an HBM4-based memory system and \rome.}
  \label{fig:overview}
  \vspace{-0.10in}
\end{figure}

Within a channel, the two PCs share 18 command/address (C/A) pins but maintain separate data pins, with 32 data pins per PC. 
HBM4 employs two distinct clock domains for the C/A and data interfaces: CK for C/A signaling and WCK for data transfer~\cite{jedec-2025-hbm4}.
Both clocks operate at double data rate (DDR) but at different frequencies.

Internally, each PC is hierarchically organized into bank groups (BGs), banks, rows, and columns.
A data access sequence begins with an \actcmd command to open a target row.
After a delay of \trcd, a column address strobe (CAS)---either a \rdcmd or \wrcmd command---is issued to access data at a 32\,B granularity (Figure~\ref{fig:overview}(a)).
To access a different row within the same bank, the currently active row must first be closed via a \precmd command, allowing a new \actcmd to be issued after a \trp delay.
The \precmd command is subject to state-dependent timing constraints: it must wait \tras after an \actcmd, \trtp after a \rdcmd, and \twl$\,+\,2\,$\tck$+\,$\twr after a \wrcmd.
HBM also supports all-bank refresh (\refab), which refreshes all banks, and per-bank refresh (\refpb), which refreshes a single bank specified by its SID and bank address while allowing accesses to other banks to proceed.

To sustain high throughput, CAS commands to different banks can be pipelined.
The minimum interval between consecutive \rdcmd or \wrcmd commands depends on bank placement: \tccdl applies to banks within the same BG, while a shorter \tccds (up to a 2$\times$ difference) applies to banks across different BGs.
Similarly, consecutive \actcmd commands to different banks are bounded by the \trrd constraint.
Because the JEDEC HBM4 specification~\cite{jedec-2025-hbm4} does not yet provide explicit timing parameters, we adopt the timing configuration from prior work~\cite{isca-2025-fbbank, hpca-2026-rome}, as summarized in Table~\ref{tbl:config1}.

\subsection{\rome: Coarse-Grained Access}
\label{subsec:2_2_rome}

\begin{table}[!tb]
    \centering
    \caption{Key parameters of HBM4}
    \label{tbl:config1}
    \Scale[1]{
    \begin{tabular}{p{0.6\columnwidth} p{0.2\columnwidth}} 
        \Xhline{3\arrayrulewidth}
        \textbf{Parameter} & \textbf{Value} \\ 
        \Xhline{1.5\arrayrulewidth}
        Channels per cube & 32\\
        Pseudo channels (PCs) per cube & 64 \\
        SIDs per cube     & 4 \\ 
        Bank groups (BGs) per PC / banks per BG & 2 / 8 \\
        Rows per bank / Columns per row & 32k / 32\\
        \Xhline{1.5\arrayrulewidth}
        CK / WCK frequency     & 2\,GHz / 4\,GHz \\
        \tck     & 0.5\,ns \\
        \Xhline{1.5\arrayrulewidth}
        \trc\,/ \trcd\,/ \tras\,/ \trp (\tck)     & 90 / 32 / 58 / 32 \\
        \tccds\,/ \tccdl (\tck)     & 2 / 4 \\
        \trrd (\tck)     & 4\\
        \trtp\,/ \twl\, / \twr (\tck)     & 8 / 4 / 32 \\
        \Xhline{0.5\arrayrulewidth}
        \Xhline{3\arrayrulewidth}
    \end{tabular}
    }
\end{table}

To exploit the large, sequential memory patterns typical of early LLMs, prior work proposed \rome~\cite{hpca-2026-rome}, which shifts the HBM interface to row-granularity access.
\rome introduces a Virtual Bank (VBA) abstraction that groups four physical banks---spanning two PCs and two BGs---into a single logical unit (Figure~\ref{fig:overview}(b)).
This eliminates the need to expose PC and BG hierarchies to the memory controller (MC), resulting in an access granularity of 4\,KB (1\,KB row per bank $\times$ 4 banks).

\begin{figure}[!tb]
  \center
  \includegraphics[width=0.98\columnwidth]{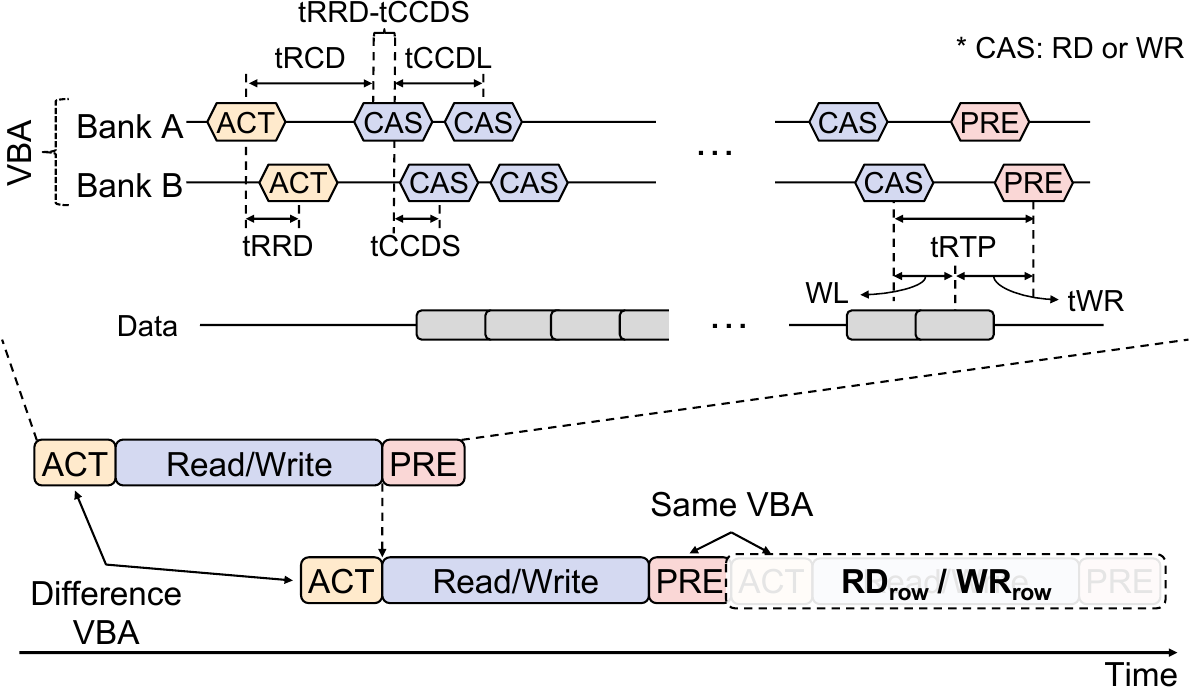}
  \vspace{-0.05in}
  \caption{DRAM command sequence of \rome's row-granularity access for one of the two PCs constituting a VBA.}
  \label{fig:sequence}
  \vspace{-0.10in}
\end{figure}

\rome replaces conventional \actcmd, \precmd, \rdcmd, and \wrcmd operations with unified row-level commands (\rdrow and \wrrow). 
A Command Generator (CG) in the HBM logic die translates each row-level request into the required \actcmd--\cascmd--\precmd sequence across the banks of the target VBA (Figure~\ref{fig:sequence}), while enforcing the underlying DRAM timing constraints.
As the HBM4 logic die is fabricated using a logic process~\cite{isscc-2026-hbm4},
the CG overhead is minimal.

By handling low-level command ordering and PC/BG interleaving inside the CG, \rome eliminates the MC's need for PC/BG-level scheduling, row-buffer-locality-aware scheduling (\eg, FR-FCFS~\cite{isca-2000-fr-fcfs}), page-policy management~\cite{intel-2024-pagepolicy,micro-2011-minimalist} (which determines whether to keep a row open or close it), and other specialized scheduling mechanisms~\cite{micro-2010-TCM,isca-2008-parbs,tpds-2016-bliss,hpca-2010-atlas,isca-2012-sms,micro-2007-stfm}.
The MC thus operates only at the VBA level with a substantially smaller state space. 
PARE~\cite{micro-2026-pare} has similarly demonstrated that simplifying such scheduling logic significantly improves MC area and energy efficiency.
This abstraction also reduces the C/A requirement from 18 to 5 pins per channel, allowing the saved pins to be reallocated to additional channels~\cite{hpca-2015-alloy,hpca-2007-fully}.

\subsection{Strengthening the \rome Baseline: A 2-pin C/A Interface}
\label{subsec:2_3_revisit}

Before comparing against \rome, we tighten its C/A budget; thus, the prior design is evaluated at its strongest rather than as originally reported.
\rome's 5-pin interface is over-provisioned relative to the rate at which its commands can be consumed. 
\rome's analysis~\cite{hpca-2026-rome} shows that consecutive RLAs are not the limiting case for C/A bandwidth, as each RLA streams an entire 4\,KB row. 
The minimum command interval occurs when a \refpb follows an RLA. 
As illustrated in Figure~\ref{fig:sequence}, the CG issues \texttt{ACT}s to distinct banks \trrd apart; the \refpb can then be issued after a further \trrd. 
Therefore, the minimum interval is $2\times$\trrd$=8$\tck.

The saving compounds across the cube. 
Removing 16 C/A pins per channel frees 512 pins over 32 channels and lowers the per-channel cost from 120 to 104 pins. 
Those 512 pins, together with 8 additional pins, support five extra channels rather than the four assumed by \rome~\cite{hpca-2026-rome}. 
Therefore, we evaluate a fully optimized \rome baseline with 37 channels per cube throughout this paper.

This analysis serves two purposes. 
It removes any advantage \name might otherwise gain from an understated baseline, and it fixes the pin budget—two pins per channel—within which \name must fit any command that adds column selectivity. 
\S\ref{subsec:5_4_ca_bw} returns to this constraint.

\begin{figure}[!tb]
  \center
  \includegraphics[width=0.98\columnwidth]{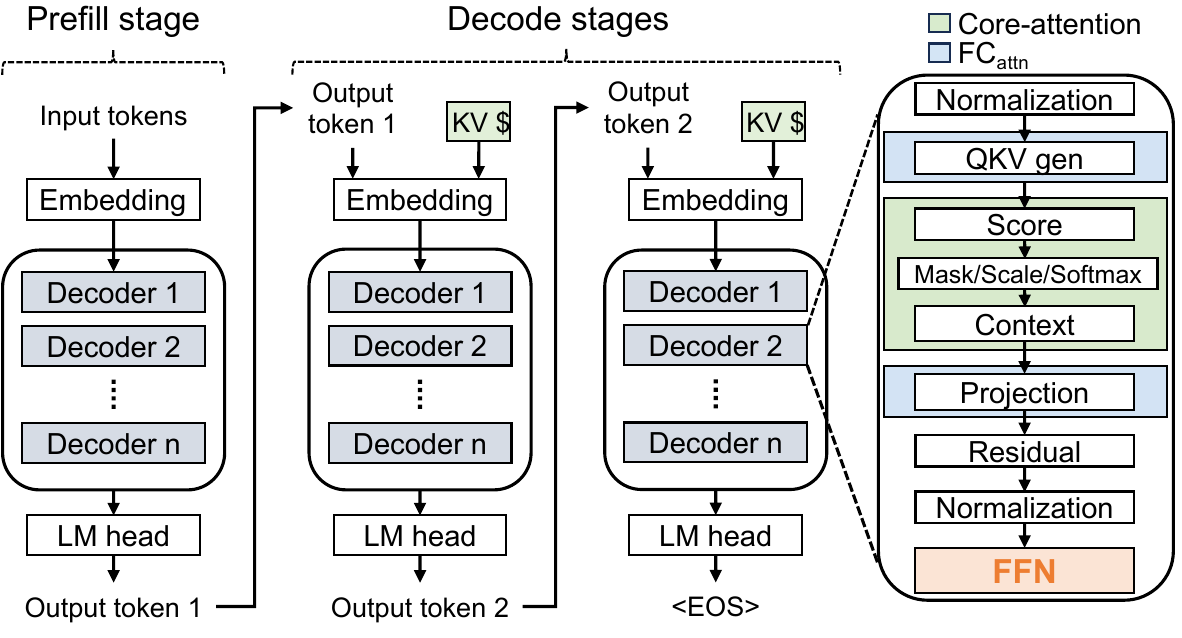}
  \vspace{-0.1in}
  \caption{A decoder-only LLM architecture.
  }
  \label{fig:llm}
  \vspace{-0.10in}
\end{figure}

\section{Characterizing the Memory Access Patterns of Modern LLMs}
\label{sec:3_motivation1}

\subsection{Where the Traffic Comes From}
\label{subsec:3_1_llm}

Inference in a decoder-only LLM (Figure~\ref{fig:llm}) proceeds in a compute-bound prefill stage and a memory-bound decode stage. 
We focus on the decode stage, which is dominated by two classes of traffic. 

The first is parameter traffic. 
Modern LLMs replace dense feed-forward networks (FFNs) with Mixture-of-Experts (MoE) layers.
Although each token activates only a small subset of experts, every expert has its own parameters, substantially increasing the total parameter footprint.
During decode, the parameters of each activated expert are fetched as large, contiguous blocks.

The second is $KV\text{-cache}$ traffic. 
Previously computed keys ($K$) and values ($V$) are retained to avoid recomputation; thus, the cache grows with context length and batch size, and reloading it for every generated token dominates memory traffic at long context lengths.

The two traffic classes do not align with layer boundaries: the attention layer itself contains both. 
Each attention layer decomposes into fully connected sublayers (\fcattn, $QKV$ generation, and output projection) and the core-attention computation---the attention-score and context operations (Figure~\ref{fig:llm}). 
\fcattn reads only model weights, so it generates bulk sequential traffic like that of the FFN layers. 
Core-attention, by contrast, reads only the $KV$ cache. 
Throughout this paper, we attribute parameter traffic to the FFN layers and \fcattn, and $KV$-cache traffic exclusively to core-attention.

These two traffic classes differ not only in volume but also in access shape.
In particular, the useful region associated with each selected token in core-attention depends on the attention architecture and the parallel execution configuration (\eg, tensor parallelism).
Attention variants that reduce the per-token $KV$ footprint (\eg, grouped-query attention and multi-head latent attention~\cite{arxiv-2025-deepseek-v3}) further shrink these regions. 
As detailed in \S\ref{subsec:6_1_meth}, under our evaluation configurations, DeepSeek-V3.2~\cite{arxiv-2025-deepseekv3.2} stores 576\,B per token per device, and Llama~4 Maverick~\cite{2025-llama4} stores 256\,B per token for $K$ and another 256\,B for $V$ on each device. 
Under a fixed granularity, fetching a single token's $KV$ cache requires 8–18 transactions at HBM4's 32\,B granularity, yet the data occupy only 6–14\% of a single row of \rome.

\begin{figure}[!tb]
  \center
  \includegraphics[width=0.98\columnwidth]{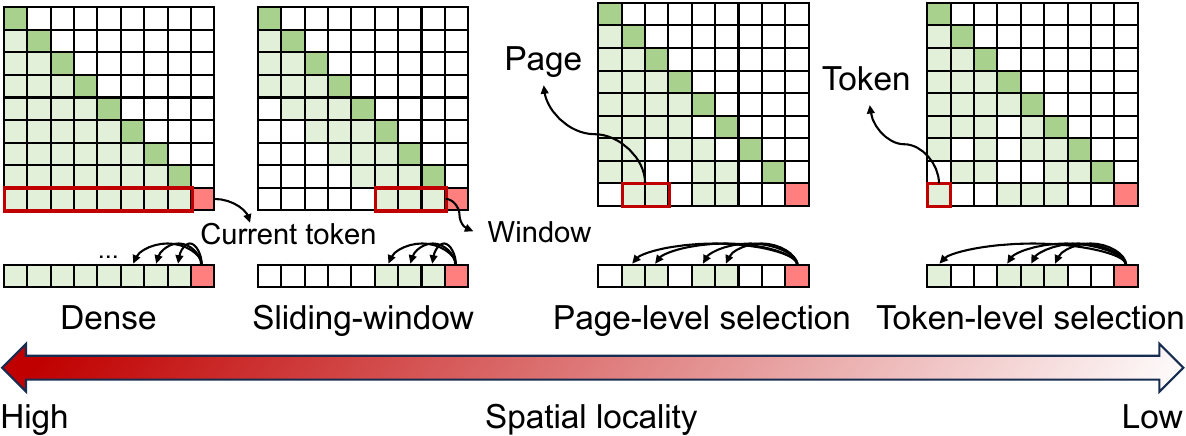}
  \vspace{-0.1in}
  \caption{Dense attention and three representative sparse-attention mechanisms, illustrating the locality spectrum of $KV$-cache accesses from contiguous windows to clustered pages and scattered token selections.}
  \label{fig:spattn}
  \vspace{-0.05in}
\end{figure}

\subsection{Locality Spectrum of $KV$-Cache Accesses}
\label{subsec:3_3_kv_access}

As context lengths ($L$) grow, attention scales as $\mathcal{O}(L^2)$ during prefill and $\mathcal{O}(L)$ during decode, with the accessed $KV$-cache volume also growing linearly.
Recent models thus adopt sparse attention mechanisms that reduce both computation and data movement by attending to only a subset of tokens.

Under dense attention, core-attention sweeps the entire $KV$ cache, producing large, sequential accesses well suited to coarse-grained interfaces.
Sparse attention disrupts this sequentiality, but the resulting accesses do not follow a single random access pattern.
Instead, existing mechanisms span a locality spectrum (Figure~\ref{fig:spattn}).
Sliding-window attention accesses a contiguous region of recent tokens~\cite{iclr-2025-duo,iclr-2024-streamingllm,arxiv-2025-gptoss}.
Page-level selection fetches selected contiguous blocks, preserving locality within each page despite global fragmentation~\cite{icml-2024-quest}.
Token-level selection chooses individual tokens and scatters smaller requests across the cache~\cite{icml-2024-sparq,arxiv-2025-deepseekv3.2}.

\begin{figure}[!tb]
  \center
  \includegraphics[width=0.92\columnwidth]{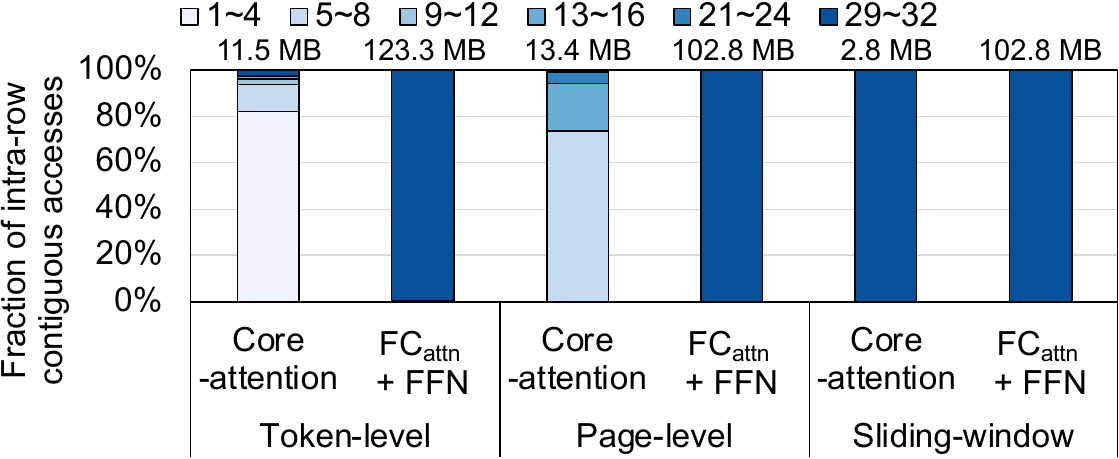}
  \caption{Distribution of consecutive columns accessed in core-attention, \fcattn, and FFN, and total memory access sizes per channel, in a single decode step. We use DeepSeek with token-level selection (batch size 512) and Llama~4 with four-token page-level selection or a 512-token sliding window (batch size 256) (\S\ref{subsec:6_1_meth}).}
  \vspace{-0.1in}
  \label{fig:distribution}
  \vspace{-0.05in}
\end{figure}

To preview how this locality spectrum translates to accesses in our design, Figure~\ref{fig:distribution} shows the per-channel distribution of consecutive columns accessed and total memory access sizes in a single decode step. 
At a context length of 8K, we use a batch size of 512 for token-level selection and a batch size of 256 for four-token page-level and 512-token sliding-window attention (\S\ref{subsec:6_1_meth}).
Across all configurations, \fcattn and FFN requests are almost exclusively full-row accesses. 
In contrast, core-attention requests exhibit a broad distribution: token-level selection is dominated by one to four consecutive columns, page-level selection accesses intermediate-length ranges, and sliding-window attention again predominantly accesses full rows.
The key design question is therefore \emph{how a memory system can efficiently serve accesses across this wide range of spatial locality}.
\section{Limitations of Fixed-Granularity Memory Interfaces on Modern LLMs}
\label{sec:4_motivation2}

We next examine whether any fixed-granularity interface can efficiently cover this locality spectrum.
To this end, we explore three fixed-granularity designs spanning conventional fine-grained HBM and \rome's coarse-grained row-level access:
(1) Coarse-grained HBM (\cghbm), which enlarges HBM4's per-channel
access granularity;
(2) Shared C/A HBM (\schbm), which shares one C/A interface across
multiple channels; and
(3) Fine-grained \rome (\fgrome), which reduces \rome's fixed 4\,KB transfer size while retaining its compact command interface and logic-die CG.

For each design point, we derive the minimum C/A pin count required to sustain its command rate from the command size and minimum command interval, and then convert the freed pins into additional channels under a comparable package pin budget, following the methodology of \S\ref{subsec:2_3_revisit}.
As summarized in Table~\ref{tbl:hbm_exploration}, no fixed granularity
simultaneously provides fine-grained selectivity, simplified control,
and high peak bandwidth.

\subsection{Coarse-Grained HBM (\cghbm)}
\label{subsec:4_1_motiv_cghbm}

The first design point, \cghbm, enlarges HBM4's per-channel access granularity beyond 32\,B. 
A coarser access unit proportionally reduces the required command rate, freeing C/A pins for additional channels. 
Table~\ref{tbl:hbm_exploration} quantifies this conversion: peak bandwidth rises to 1.063$\times$ at 64\,B and 1.125$\times$ at 128\,B, saturating at 1.156$\times$ for 512\,B–1\,KB, beyond which the C/A pin count cannot fall below the number required for row and maintenance commands.

The bandwidth gain, however, comes with substantial costs.
First, a coarser access unit requires costly modifications to the DRAM die.
Because $\texttt{tCCDL}=2\cdot\texttt{tCCDS}$, sustaining full channel bandwidth requires doubling the internal datalines.
Prior work has shown that such additional datalines incur substantial DRAM-die area overhead~\cite{micro-2017-fgdram}.
Second, \cghbm leaves the control complexity of conventional HBM largely intact.
Because only the transfer size changes, the MC must still issue \actcmd, \precmd, and \rdcmd/\wrcmd commands, track per-bank states and timing constraints, and perform command scheduling and page-policy management over the fully exposed HBM hierarchy.
Finally, the enlarged fixed granularity directly translates into overfetch as spatial locality weakens.
Because selected tokens contribute only 256--576\,B fragments (\S\ref{subsec:3_1_llm}), the bandwidth-maximizing 512\,B--1\,KB accesses frequently transfer unused data.
Given its substantial DRAM-die area overhead, we exclude \cghbm from further consideration.

\begin{table}[t]
\centering
\caption{Bandwidth increase by access granularity}
\label{tbl:hbm_exploration}
\newcommand{\hmuse}[1]{\cellcolor{teal!#1}}
\newcommand{\hmnouse}[1]{\cellcolor{white!#1}}
\begin{tabular}{r | c c c}
\toprule
\makecell{Access \\ granularity} & \cghbm & \schbm & \fgrome \\
\midrule
32 B   & \hmuse{5}1.000  & \hmuse{5}1.000  &  \hmnouse{0}X  \\
64 B  & \hmuse{24}1.063 & \hmuse{24}1.063 &  \hmnouse{0}X  \\
128 B & \hmuse{48}1.125 & \hmuse{48}1.125 & \hmuse{36}1.094 \\
256 B & \hmuse{48}1.125 & \hmuse{5}1.000 & \hmuse{48}1.125 \\
512 B & \hmuse{60}1.156 & \hmuse{5}1.000 & \hmuse{60}1.156 \\
1024 B & \hmuse{60}1.156 & \hmuse{5}1.000 & \hmuse{60}1.156 \\
2048 B &   \hmnouse{0}X &   \hmnouse{0}X & \hmuse{60}1.156 \\
4096 B &   \hmnouse{0}X &   \hmnouse{0}X & \hmuse{60}1.156 \\
\bottomrule
\end{tabular}
\vspace{-0.15in}
\end{table}

\subsection{Shared C/A HBM (\schbm)}
\label{subsec:4_2_motiv_schbm}

An alternative to enlarging the granularity is to amortize the C/A interface across channels. 
We refer to this design as \schbm. 
In \schbm, $N_{CH}$ channels share a single 18-pin C/A interface and operate in lockstep, reducing the effective pin cost per channel from 120 to $120 - 18 + 18/N_{CH}$ pins. 
More channels are added in units of complete groups, each group costing $N_{CH}\times102 + 18$ pins.
Given the pin budget of a 32-channel HBM4 cube ($32\times120=3{,}840$), this yields 17 groups (34 channels, 1.063$\times$) at $N_{CH}$ = 2 and 9 groups (36 channels, 1.125$\times$) at $N_{CH}$ = 4 (Table~\ref{tbl:hbm_exploration}).
As $N_{CH}$ increases, however, the cost of adding one complete group also grows, so the remaining pins are often insufficient to instantiate an additional group.

\schbm avoids the costly DRAM-die modifications of \cghbm, but trades them for limitations in scalability and implementation.
Group-level provisioning also limits the bandwidth gain to 1.125$\times$ at $N_{CH}=4$, below \cghbm's 1.156$\times$ ceiling.
Finally, \schbm retains HBM4's scheduling complexity and introduces cross-channel alignment constraints~\cite{isscc-2020-crosstalk, aspdac-2025-witch,jssc-2025-transceiver}.

\subsection{Fine-Grained \rome (\fgrome)}
\label{subsec:4_3_motiv_rome}

The third design point, \fgrome, reduces \rome's fixed 4\,KB transfer size to 128\,B--2\,KB while preserving its compact command abstraction, logic-die CG, and simplified scheduling.
This reduces overfetch, but the granularity remains fixed. 
Under \rome's strict close-page policy, a full-row transfer at a sub-row granularity requires multiple \actcmd--\cascmd--\precmd sequences, increasing command and activation overhead.
Moreover, below 512\,B, the shortened bursts and added column offset raise the C/A command rate beyond what the 2-pin interface can sustain, reducing the channel count to 36 at 256\,B and 35 at 128\,B (Table~\ref{tbl:hbm_exploration}).
At 512\,B and above, the full bandwidth gain is preserved, but overfetch remains.
Thus, finer granularities penalize sequential transfers and channel expansion, whereas coarser granularities fail to eliminate overfetch.

\subsection{Goal: Column Selectivity with Simplified Control}
\label{subsec:4_4_goal}

The preceding analysis exposes fundamental trade-offs in fixed-granularity interfaces: fine-grained accesses provide selectivity but incur high control overhead, whereas coarse-grained accesses simplify control and enable channel expansion but suffer from overfetch as locality weakens.
As shown by our design-point evaluation in \S\ref{subsec:6_3_explore}, these fixed-granularity alternatives remain suboptimal.
We therefore propose \name, which preserves a simplified row-level
interface while providing column-selective transfers through a variable
granularity that adapts to workload locality.

\section{The \name Architecture}
\label{sec:5_contribution}

\begin{figure}[!tb]
  \center
  \includegraphics[width=0.95\columnwidth]{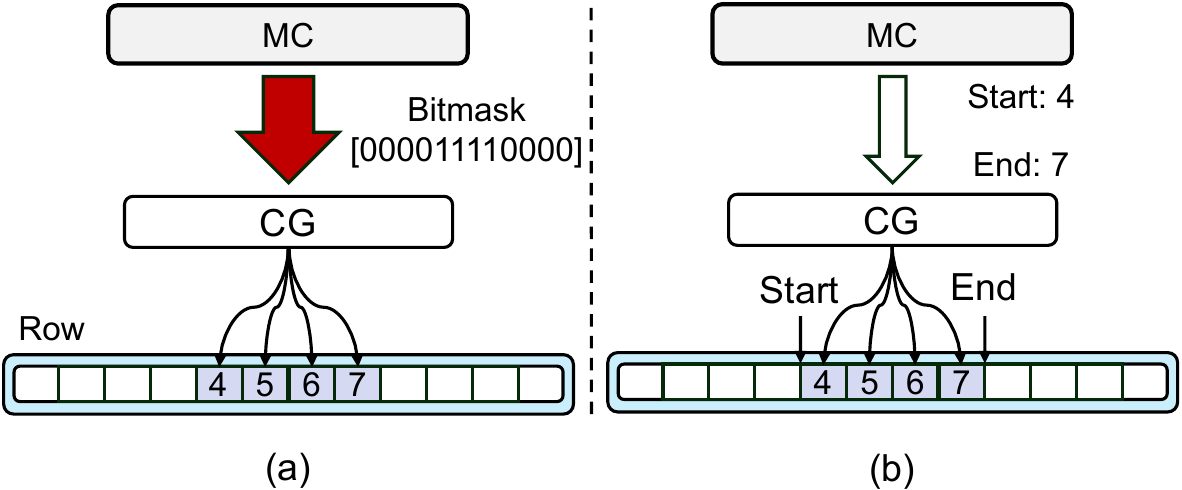}
  \vspace{-0.1in}
  \caption{(a) Per-column indexing and (b) range-based indexing for selective column transfer.}
  \label{fig:design_space}
  \vspace{-0.1in}
\end{figure}

\name introduces column-level access (CLA, using \rdcol and \wrcol) and extends the logic-die command generation accordingly, while retaining \rome's VBA organization and row-level access (RLA, using \rdrow and \wrrow).
RLA transfers an entire 4\,KB VBA row, whereas CLA transfers a selected portion of the row.

\subsection{Design Rationale: Range-Based Selectivity}
\label{subsec:5_1_goal}

The primary design challenge in supporting CLA is introducing column-level selectivity without re-exposing the complex, fine-grained DRAM structure to the MC or inflating the compact C/A interface.

One potential approach is per-column indexing (\cihbm), where the MC transmits a bitmask of all selected columns within a row (Figure~\ref{fig:design_space}(a)).
While this configuration provides higher selectivity for scattered accesses, it requires an additional 32-bit multi-hot vector as metadata to address the 32 columns within a single row.
The resulting 56-bit command, including a 24-bit common header and a 32-bit multi-hot vector (\S\ref{subsec:5_3_interface}), requires 14\,\tck over the 2-pin interface, making it difficult to sustain the required command rate.
Meeting the target command bandwidth requires four C/A pins, reducing the supported channel count from 37 to 36.

Instead, \name adopts a range-based selective transfer mechanism (Figure~\ref{fig:design_space}(b)), where a CLA command specifies the start and end columns of the required data span.
Although this range-based scheme compromises precise selectivity for arbitrary non-contiguous column accesses, our workload characterization in \S\ref{sec:3_motivation1} confirms that sparse LLM accesses retain structured locality.
We also quantitatively compare \cihbm against range-based \name in \S\ref{sec:6_evaluation}.

Consequently, \name selects range-based indexing as a practical design point: it captures the residual spatial clustering in sparse-attention traffic, substantially reduces redundant data transfers, and limits the CLA command size to 34\,bits (Table~\ref{tbl:cmd_format}).
We examine whether the 2-pin C/A interface can sustain the required CLA command rate (\S\ref{subsec:5_4_ca_bw}).

\subsection{Variable-Granularity Request Generation}
\label{subsec:5_2_generation}

\name targets accelerator architectures with brawny compute cores (\eg, Google TPUs~\cite{google-2026-tpuv8}), where coarse-grained computation is supported by descriptor-driven engines that issue large, contiguous memory transfers.
For example, TPUs use DMA engines~\cite{google-2026-tpuv8} or address-generation units~\cite{isca-2021-tenlessons,isca-2004-imagine} to stage data into on-chip scratchpads, while recent NVIDIA GPUs provide TMA for descriptor-based tensor transfers ~\cite{nvidia-h100,nvidia-b200}.
In both cases, the core specifies a contiguous memory region, and the transfer engine partitions and issues the corresponding requests.

To generate \name commands, the attention kernel identifies the selected tokens and partitions the corresponding $KV$-cache address ranges at 4\,KB page boundaries, matching the conventional OS page size of AI accelerators~\cite{google-2026-tpupage, nvidia-2026-gpupage}.
For each page, the kernel provides the transfer engine with the page address with the start and end offsets of the requested data.
For a 4\,KB page, the memory-management unit (MMU) translates the virtual page number into the corresponding physical page number while preserving the 12-bit page offset.
The engine therefore forwards the physical page number together with the unchanged OS page start and end offsets to the MC.
Because each 4\,KB OS page maps to one VBA row (\S\ref{subsec:5_3_interface}), a full region is issued as an RLA, whereas a partial region is issued as a CLA with start and end column indices.

When the requested data within a page form multiple disjoint ranges, the engine generates a separate CLA command for each maximal contiguous range.
For example, if columns 1--2 and 6--7 are selected, the engine generates separate CLA commands for columns 1--2 and 6--7, rather than a single command covering columns 1--7, thereby avoiding the transfer of unselected columns.
Because these ranges reside in the same VBA, the two CLA commands are served sequentially, increasing access latency.
However, concurrent accesses to other VBAs can be interleaved with these serialized accesses, avoiding idle gaps and sustaining back-to-back data transfers.
This trade-off is acceptable for bandwidth-bound LLM inference, whose performance is more sensitive to sustained bandwidth than to memory access latency.

\subsection{Memory Interface of \name}
\label{subsec:5_3_interface}

\noindent
\textbf{Command format.}
The four commands shown in Table~\ref{tbl:cmd_format} are the primary data-access primitives of \name, rather than the complete command set exposed at the MC-to-CG interface. 
Besides \rdrow, \wrrow, \rdcol, and \wrcol, this interface must retain nine distinct maintenance operations, including \refcmd and other DRAM-management commands. 
Thus, \name supports 13 operations in total, requiring a 4-bit opcode field ($\lceil \log_2 13 \rceil = 4$). 
The CG expands only the four data-access primitives into ACT, RD/WR, and PRE sequences; maintenance commands remain explicitly encoded and are handled separately.

\begin{table}[t]
\centering
\caption{RLA and CLA command formats.}
\vspace{-0.05in}
\setlength{\tabcolsep}{3pt}
\renewcommand{\arraystretch}{1.25}
\begin{tabular}{|c|c|c|c|c|c|c|}
\hline
 & \textbf{4-bit} & \textbf{2-bit} & \textbf{3-bit} & \textbf{15-bit} & \textbf{5-bit} & \textbf{5-bit} \\
\hline
\rdrow / \wrrow
& Opcode & SID & VBA & Row & \multicolumn{2}{c|}{} \\
\hline
\rdcol / \wrcol
& Opcode & SID & VBA & Row & \cellcolor{red!15}Start & \cellcolor{red!15}End \\
\hline
\end{tabular}
\vspace{-0.15in}
\label{tbl:cmd_format}
\end{table}

As shown in Table~\ref{tbl:cmd_format}, both RLA and CLA share a common 24-bit header: a 4-bit \texttt{Opcode}, a 2-bit \texttt{SID}, a 3-bit \texttt{VBA} identifier, and a 15-bit \texttt{Row} address.
The 3-bit \texttt{VBA} field selects one of eight VBAs, each comprising the corresponding banks across the two PCs.
For an RLA command, this 24-bit header constitutes the entire payload, implicitly requesting all 32 columns of the target row.
A CLA command appends two 5-bit fields---\texttt{Start} and \texttt{End}---to specify the precise column bounds, resulting in a 34-bit command.
This compact, range-based encoding strictly bounds the command size, avoiding the larger payload of explicit per-column bit vectors.

Conceptually, \name's interface represents a modern reinterpretation of a classic DRAM insight, originally popularized by Extended Data Out (EDO) and Burst EDO DRAM~\cite{isca-2002-edo,compcon-1996-edo,synth-2019-innovation}: once a row is activated, localized accesses within that row should be served with minimal overhead.
\name adapts this philosophy for a highly parallel HBM-based system while operating within a minimized C/A interface, enabling continuous data retrieval without increasing the command signaling frequency.

\begin{figure}[!tb]
  \center
  \includegraphics[width=0.98\columnwidth]{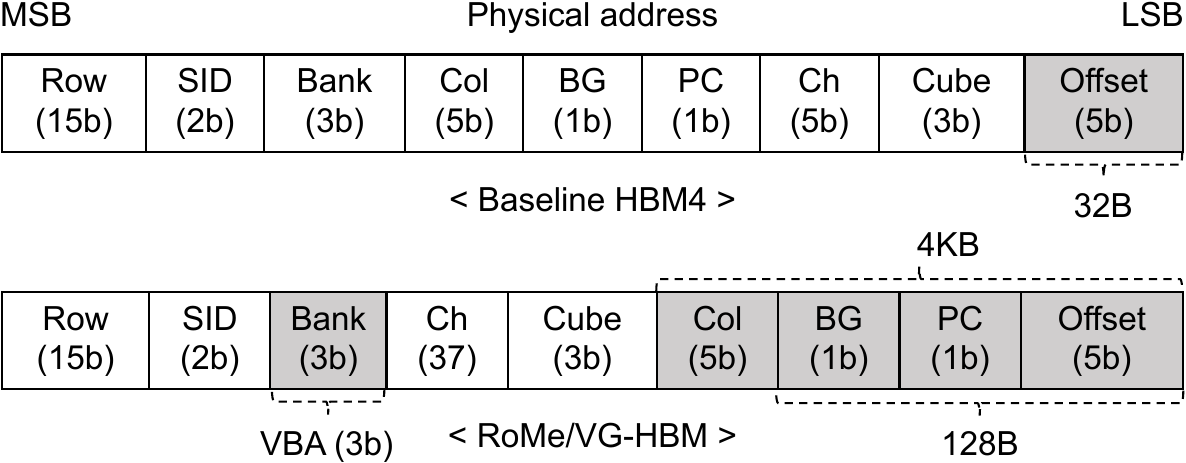}
  \vspace{-0.1in}
  \caption{DRAM address mapping of baseline HBM4 and \rome/\name, respectively.}
  \label{fig:mapping}
  \vspace{-0.1in}
\end{figure}

\noindent
\textbf{DRAM address mapping.}
Figure~\ref{fig:mapping} shows the physical-address-to-DRAM mapping for baseline HBM4 and \rome/\name.
In HBM4, physical address bits are sequentially mapped from the LSB to the MSB as follows: cache-line offset (Offset), cube, channel (Ch), PC, BG, column (Col), Bank, SID, and row.
Placing the channel and cube bits near the LSBs maximizes channel utilization through fine-grained 32\,B cache-line interleaving, while the subsequent PC and BG bits expose pseudo-channel and bank-group parallelism.

In contrast, \name keeps each 4\,KB VBA row within a single channel because both RLA and CLA operate on one VBA row.
Accordingly, all address bits below the 4\,KB boundary select data within a single VBA row spanning two PCs and BGs, while the cube and channel bits are placed directly above this boundary.
Although 37 is not a power-of-two, the channels can be indexed efficiently using established modulo-arithmetic techniques~\cite{micro-2014-ami,amd-2015-nested,sc-1991-euclidean,tc-1982-primememory}.
The subsequent BG and Bank bits form the 3-bit VBA index, with the row bits placed at the uppermost positions to reduce row-buffer conflicts.

For both baseline HBM4 and \rome/\name, we swept multiple address mappings, including XOR-based hashing ~\cite{ccs-24-gaussian-elimination,tc-05-xor-based-hash, ccs-24-principled,msr-21-mfit,sp-24-hashfunction,sec-25-mcsee}.
The linear mappings shown in Figure~\ref{fig:mapping} performed best in our sweep, although their performance differed only marginally from that of the XOR-based variants.
We therefore use the simpler linear mappings throughout the evaluation.

\subsection{C/A Pin Bandwidth Analysis}
\label{subsec:5_4_ca_bw}

A critical requirement of \name is preserving the minimal 2-pin C/A interface that enables \rome's expanded 37-channel configuration.
To verify that the extended 34-bit CLA command does not violate this constraint, we must compare the \emph{Command-Delivery Interval} (CDI), which is the time required to serialize and transmit one complete CLA command, against the \emph{Access-Constrained Interval} (ACI), which is the minimum interval between two commands required by the DRAM to sustain continuous data transfer.

At a clock (CK) frequency of 2\,GHz (\tck $= 0.5$\,ns) with DDR signaling (\S\ref{subsec:2_1_hbm}), a 24-bit RLA command requires a CDI of 6\,\tck (3\,ns).
This easily satisfies \rome's conservative 8\,\tck bound (\S\ref{subsec:2_3_revisit}), which is dictated by the worst-case insertion of a \refcmd command.
A 34-bit CLA command, by contrast, requires a CDI of 8.5\,\tck (4.25\,ns), seemingly violating the 8\,\tck bound.

\begin{figure}[!tb]
  \center
  \includegraphics[width=0.96\columnwidth]{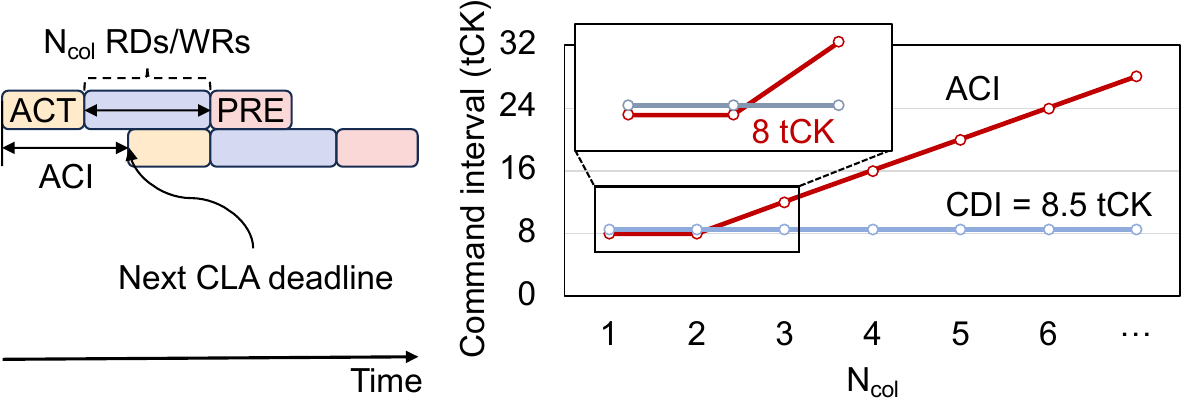}
  \vspace{-0.05in}
  \caption{Minimum interval between two CLA commands required to sustain continuous data transfer (ACI), and time required to transmit a single CLA command (CDI), as a function of the number of column accesses per CLA command (\ncol).}
  \label{fig:ca_bw}
  \vspace{-0.1in}
\end{figure}

However, the 8\,\tck bound is driven by coarse-grained refresh operations, which can be flexibly scheduled via refresh postponement~\cite{jedec-2025-hbm4,taco-2014-refpaus}.
The true steady-state limit is the ACI dictated by the data transfer stream.
As illustrated in Figure~\ref{fig:ca_bw}, to sustain continuous data transfer, the MC must deliver the next CLA command early enough so that its data burst begins immediately after the current command's burst finishes.

To calculate this required interval between commands, we measure from the \actcmd of the current command to the \actcmd of the next.
This span equals the time from the current \actcmd to the end of its \rdcmd/\wrcmd data burst, minus the time from the next \actcmd to the start of its own data burst (Figure~\ref{fig:ca_bw}).
Because these two \actcmd-to-burst timing offsets are identical, they cancel out.
Consequently, the required command interval is dictated entirely by the duration of the data transfer.
However, each VBA access requires two \actcmd commands per PC, and consecutive \actcmd commands must be separated by \trrd.
Thus, the first \actcmd of two consecutive VBA accesses must be separated by at least $2\cdot$\trrd.

Let \ncol denote the number of columns transferred by a CLA command. Each column access contributes two \rdcmd/\wrcmd slots separated by the short column-to-column delay ($t_{\mathrm{CCDS}}$).
Therefore, the ACI is formally defined as:
\begin{equation}
\label{eq:req_interval}
\text{ACI (\tck)} = \max(2 \cdot t_{\mathrm{RRD}},\, 2 \cdot t_{\mathrm{CCDS}} \cdot N_{\mathrm{col}})
\end{equation}

As illustrated in Figure~\ref{fig:ca_bw}, when \ncol $\ge 3$, the data transfer duration bounds the ACI (12\,\tck or greater).
Because the ACI exceeds the 8.5\,\tck CDI, the 2-pin C/A interface sustains continuous back-to-back data transfers.

A bottleneck only emerges for extremely narrow accesses where \ncol $\le 2$.
In these cases, the ACI is limited by $2 \cdot t_{\mathrm{RRD}}$ (8\,\tck), which is shorter than the 8.5\,\tck CDI, making the system transiently C/A-bandwidth-bound.
We evaluated three architectural alternatives to address this edge case:
\textbf{1) Increasing the number of C/A pins from 2 to 3}, which eliminates the CDI bottleneck but reduces the channel count per cube from 37 to 36.
\textbf{2) Compressing the \texttt{Start}/\texttt{End} fields}, which removes one bit from each index and reduces the CLA command to 32 bits (CDI $= 8$\,\tck).
This compression doubles the minimum access granularity from 128\,B to 256\,B, increasing overfetch and transfer energy for fine-grained or unaligned accesses.
\textbf{3) Tolerating the 0.5\,\tck penalty}, which retains the 2-pin interface and 128\,B granularity, accepting a 0.5\,\tck stall only when \ncol $\le 2$.

Through empirical workload analysis (\S\ref{subsec:6_1_meth}), we found the third option to be most effective.
In our evaluation, transfers with \ncol $\le 2$ account for 0\% of commands in Llama 4 and only 0.57\% in DeepSeek-V3.2 during the decode stage.
Consequently, the 0.5\,\tck penalty incurs less than a 0.1\% performance overhead.
Further, when explicitly evaluating the 256\,B-granularity variant (\textbf{Option 2}), we observed that eliminating 0.5\,\tck command overhead did not offset the penalty of increased data overfetch.
By prioritizing data path efficiency over a rare command path stall, \name successfully preserves the aggressive 2-pin C/A configuration and fine-grained 128\,B selectivity with negligible performance overhead.

\subsection{Command Generator Architecture}
\label{subsec:5_5_cg}

\begin{figure}[!tb]
  \center
  \includegraphics[width=0.96\columnwidth]{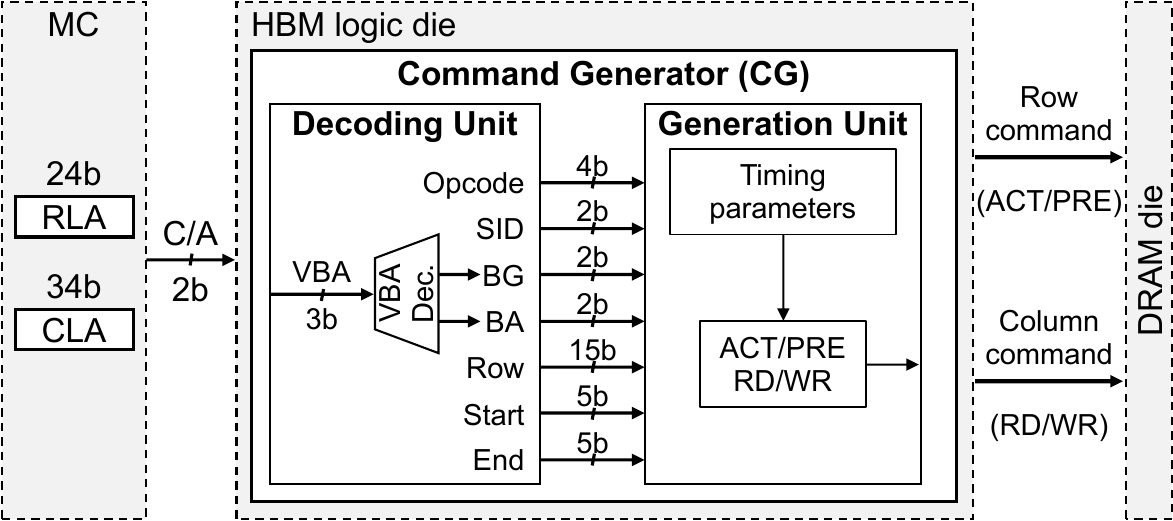}
    \caption{Overview of \name's per-channel CG. The decoding unit decodes RLA/CLA commands, and the generation unit converts them into conventional DRAM commands.}
  \label{fig:cg}
  \vspace{-0.15in}
\end{figure}

The logic-die CG operates as an expansion engine rather than a scheduler; it immediately translates incoming RLA and CLA instructions into standard DRAM sequences (\actcmd, \rdcmd/\wrcmd, \precmd) while autonomously enforcing lower-level timing constraints (Figure~\ref{fig:cg}).

The CG comprises a Decoding Unit and a Generation Unit.
The Decoding Unit continuously monitors the 2-pin C/A interface, assembling the 4-bit opcode.
Upon detecting a valid opcode, the unit determines the command length and parses the payload.

Once the Decoding Unit has parsed the payload, the Generation Unit takes over, issuing the corresponding row and column commands to the DRAM dies only when the relevant timing constraints (\eg, \trcd and \trp) are met.
For CLA commands, it iterates solely through the column range specified by the \texttt{Start} and \texttt{End} fields.
By offloading this expansion to the logic die, the CG shields the MC from the complexities of timing constraint management.
We implement this CG logic in Verilog and analyze its negligible area and energy overheads in \S\ref{subsec:6_3_area_energy}.

\subsection{Memory Controller Implications}
\label{subsec:5_6_mc}

Because \name shifts fine-grained timing enforcement to the logic die, the MC remains as simple as \rome's.
The MC continues to schedule requests at the logical VBA level, entirely agnostic to PCs or BGs.
The MC schedules CLA commands using the ACI derived in \S\ref{subsec:5_4_ca_bw}, without maintaining the PC- or BG-level timing constraints.

The sole architectural complexity introduced by \name over \rome is an increase in the number of concurrent states the MC must track.
In \rome, the lengthy duration of a full 4\,KB RLA data transfer naturally restricts the system to a maximum of two concurrently active VBAs.
\name's CLA mode, however, enables fine-grained, short-burst transfers, allowing more VBAs to be active simultaneously.

To bound the number of VBA states that the MC must track, we consider the maximum number of concurrently active VBAs.
This worst case occurs for the shortest CLA accesses ($N_{\mathrm{col}} = 1$), because they minimize the command-issue interval to 8.5\,\tck and therefore initiate new VBA accesses at the highest rate.
We then calculate the maximum bank occupancy time---the interval from the initial \actcmd until \precmd completes and the bank becomes available for the next \actcmd.
This interval is dictated by:
\begin{equation}
\label{eq:read_occ}
\max(t\mathrm{RCD} + t\mathrm{RTP},\ t\mathrm{RAS}) + t\mathrm{RP}
= 90\,t\mathrm{CK}
\end{equation}
for reads, and
\begin{equation}
\label{eq:write_occ}
\max(t\mathrm{RCD} + \mathrm{WL} + 
2t\mathrm{CK} + 
t\mathrm{WR},\ t\mathrm{RAS}) + t\mathrm{RP}
= 102\,t\mathrm{CK}
\end{equation}
for writes (\S\ref{subsec:2_1_hbm}).
Because write operations determine the longest bank occupancy time, the maximum number of simultaneously active VBAs under peak-bandwidth operation is $\lceil 102/8.5 \rceil = 12$.

\name uses the same page and scheduling policy as \rome~\cite{hpca-2026-rome}. 
Because an RLA/CLA command fully streams the requested data within a single VBA row, the MC precharges the target VBA row immediately after the access concludes, which obviates the need for a dedicated page policy.
For command scheduling, the MC uses a simplified FR-FCFS policy without row-hit prioritization, selecting the oldest request that targets an idle VBA (Table~\ref{tbl:config2}).

While tracking 12 active VBAs is an increase over \rome's 2, it incurs marginal hardware overhead.
Each VBA requires tracking only a simple four-state finite state machine (idle, refresh, reading, writing)~\cite{hpca-2026-rome}.
Thus, \name secures fine-grained selectivity while retaining a scheduling abstraction that is substantially simpler than managing traditional, fully exposed HBM architectures.

\name supports both \refab and \refpb.
During \refab, all VBAs in the target channel are unavailable for \trfcab, as in conventional HBM.
For \refpb, refreshing any constituent bank temporarily makes the entire VBA unavailable.
To avoid serializing these refreshes, the MC issues one VBA-level refresh operation every $2\times$\trefipb, and the CG expands it into four \refpb---two for each PC comprising the VBA~\cite{hpca-2026-rome}.
This allows their refresh windows to overlap, reducing the VBA stall relative to two fully serialized refresh operations.

\section{Evaluation}
\label{sec:6_evaluation}
We evaluate the performance, area overhead, and energy consumption of \rome, \name, and \cihbm against a conventional HBM4-based memory system. 
We integrate each design into an LLM inference accelerator.
To isolate performance gains induced by channel expansion, we also introduce and evaluate the iso-channel configurations (\ie, fixed at 32 channels) of both \rome and \name, denoted as \isorome and \isoname, respectively.
Finally, we compare the energy-delay product (EDP) of the remaining fixed-granularity alternatives (\ie, \cghbm, \schbm, and \fgrome) against \name.

\begin{figure*}[!tb]
  \center
  \includegraphics[width=0.95\linewidth]{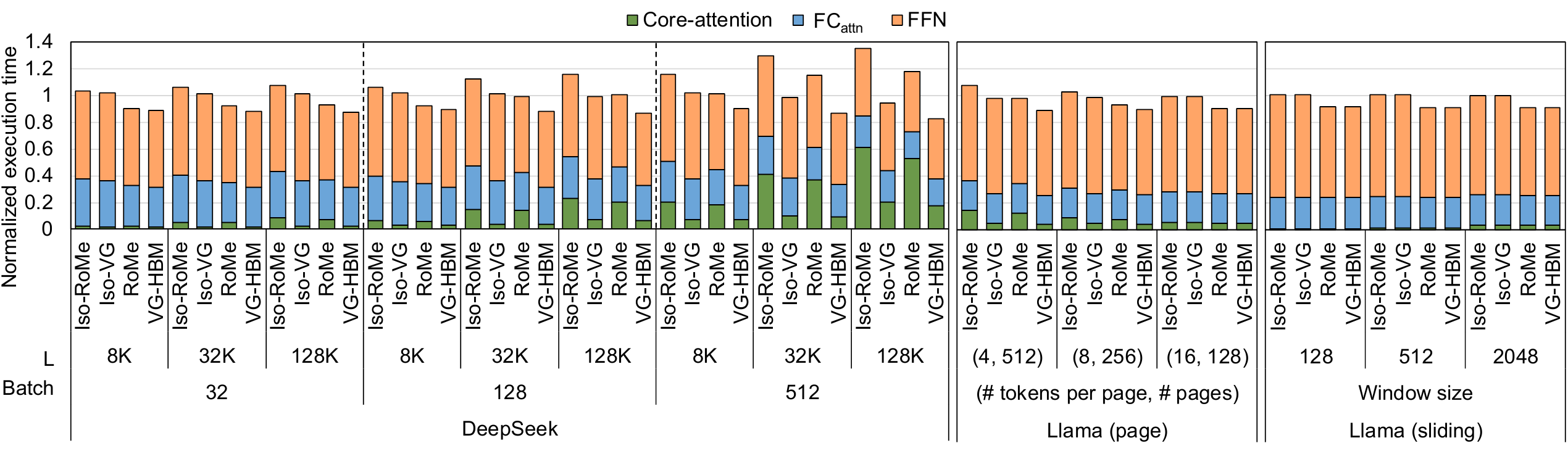}
  \vspace{-0.13in}
  \caption{Execution time of \isorome, \isoname, \rome, and \name, normalized to HBM4, under token-level (DeepSeek), page-level (Llama (page)), and sliding-window (Llama (sliding)) sparse attention. $L$ indicates context length.}
  \vspace{-0.09in}
  \label{fig:perf}
\end{figure*}

\subsection{Methodology}
\label{subsec:6_1_meth}
{
\renewcommand{\arraystretch}{1}
\setlength{\tabcolsep}{4pt}
\setlength{\arrayrulewidth}{0.5pt}  
\begin{table}[t]
    \centering
        \caption{Configurations of HBM4, \rome, \cihbm, and \name}
        \label{tbl:config2}
        \begin{adjustbox}{width=\columnwidth,center}
        \begin{tabular}{l|ccccc}
        \Xhline{2\arrayrulewidth}
          & HBM4 & \rome & \cihbm & \name \\
        \Xhline{2\arrayrulewidth}
        Channels/cube & 32 & 37 & 36 & 37 \\
        Bandwidth/cube & 2\,TB/s & 2.31\,TB/s & 2.25\,TB/s & 2.31\,TB/s \\
        Access granularity & 32\,B & 4\,KB & 128\,B-4\,KB & 128\,B-4\,KB\\
        Page policy & Open~\cite{intel-2024-pagepolicy} & - & - & - \\
        Scheduling policy & FR-FCFS~\cite{isca-2000-fr-fcfs} & \multicolumn{3}{c}{FR-FCFS w/o row-hit} \\
        \Xhline{2\arrayrulewidth}
    \end{tabular}
    \end{adjustbox}
    \vspace{-0.15in}
\end{table}
}

We modified LLMSimulator~\cite{git-2024-LLMSimulator}, which is built on Ramulator 2~\cite{arxiv-2023-ramulator2}, following prior work~\cite{hpca-2026-rome,micro-2024-duplex,arxiv-2025-mla}.
Table~\ref{tbl:config2} summarizes the memory configurations of HBM4, \rome, \cihbm, and \name.
\isorome and \isoname retain the exact configurations of \rome and \name, respectively, except that both use a 32-channel configuration.

\noindent
\textbf{System configuration.}
We modeled a baseline system with 32 accelerators, each with eight HBM4 cubes and an arithmetic intensity of 280 Op/B~\cite{hpca-2026-rome}. 
The eight cubes provide a total memory capacity of 512\,GB per accelerator.
The simulator models the overlap between memory access and computation using standard pipelining techniques, such as double buffering~\cite{nvidia-2026-doublebuf}.

The baseline HBM4 system consists of 64 PCs (32 channels) per cube, where two PCs form one channel.
\rome and \name provide 37 channels per cube, yielding 1.16$\times$ the peak memory bandwidth of HBM4, \isorome, and \isoname.
\cihbm uses a 32-bit column bitmask to select 128\,B columns within a VBA row.
Because \cihbm supports the same 128\,B--4\,KB variable access granularity as \name, we apply the same latency-variation-based C/A bandwidth analysis (\S\ref{subsec:5_4_ca_bw}), which yields a 56-bit command and a 4-pin C/A interface.
This interface supports 36 channels per cube---the same channel count as \schbm and one fewer than \name and \fgrome.
The access granularity is 32\,B in HBM4, 4\,KB in \rome, and configurable from 128\,B to 4\,KB (in 128\,B increments) in \name and \cihbm.

\noindent
\textbf{Workloads.}
We evaluated two contemporary LLMs: DeepSeek-V3.2 671B (DeepSeek hereafter)~\cite{arxiv-2025-deepseekv3.2} and Llama~4 Maverick 400B (Llama hereafter)~\cite{2025-llama4}.
DeepSeek employs token-level sparse attention~\cite{arxiv-2025-deepseekv3.2}, selecting 2,048 tokens per query.
Its core-attention includes a dense indexer that determines which tokens to attend to.
For Llama, we applied and evaluated two sparse attention variants: page-level selection (Llama (page)) and sliding-window attention (Llama (sliding)).
For the page-level selection method, we fixed the total number of selected tokens to match DeepSeek's (\ie, 2,048) and varied the number of tokens per page across 4, 8, and 16 (corresponding to 512, 256, and 128 selected pages, respectively).
We randomly generated the selected pages and did not model an indexer for this controlled configuration, as page-level selection is not inherent to Llama.
Further, we evaluated selection variants across 10 independent runs with random token selection, demonstrating \name's robustness under various selection patterns.
For sliding-window attention, we varied the window size among 128, 512, and 2048 tokens.
For both models, the $KV$-cache data are laid out contiguously in physical address space.

We evaluated both models using context lengths of 8K, 32K, and 128K.
For Llama~4, we used total batch sizes of 16, 64, and 256 to fit within the available memory capacity.
Because DeepSeek has a smaller per-token $KV$-cache footprint due to its multi-head latent attention (MLA)~\cite{arxiv-2025-deepseek-v3}, we used larger batch sizes of 32, 128, and 512.
For Llama (page), we reported results averaged across all batch sizes and context lengths. 
For Llama (sliding), because performance varies little with context length in this setting, we fixed the context length at 128K and reported results averaged across all batch sizes.

\noindent
\textbf{Parallelism/precision.}

DeepSeek used FP8 precision with a data parallelism (DP) degree of 8.
As DeepSeek employs MLA, DP is more efficient than tensor parallelism (TP)~\cite{arxiv-2025-mla}.
In contrast, Llama used BF16 precision with a TP degree of 8.
For both, the FFN layers were implemented as MoE and distributed across devices using an expert parallelism (EP) degree of 8.

\subsection{Performance}
\label{subsec:6_2_perf}

We measured time per output token (TPOT) in the decode stage, normalized it to the baseline, and broke it down into the core-attention, \fcattn, and FFN layers.
We additionally measured the overfetch ratio, which represents how much data \rome or \name transfers relative to baseline HBM4. 
We excluded the prefill stage, as it is compute-bound, exhibiting little sensitivity to the memory system design.

We made the following key observations.
First, \emph{\name consistently performs best overall across the three sparse attention methods.} 
Figure~\ref{fig:perf} shows the execution time of systems equipped with \rome and \name normalized to baseline HBM4. 
Across three sparse attention locality regimes, \name improves performance over the baseline by 14.1\% for DeepSeek, 10.3\% for Llama (page), and 8.7\% for Llama (sliding) on average, enabled by the channel expansion.
Compared with \rome, \name improves decode performance by 13.6\% for DeepSeek and 3.5\% for Llama (page), while matching \rome's performance on Llama (sliding).
These results demonstrate that \name's adaptive access granularity enables robust performance across diverse locality patterns.
Overall, \name outperforms both fixed-granularity baselines, HBM4 and \rome.

To isolate the effect of access granularity from channel scaling, we evaluate the iso-channel configurations with 32 channels, matching baseline HBM4. 
Under DeepSeek, \isoname performs comparably to HBM4, whereas \isorome is 12.2\% slower on average. 
Under Llama (page), \isoname again performs comparably to HBM4, whereas \isorome is 3.2\% slower on average. 
Under Llama (sliding), which accesses data densely, both iso-channel configurations perform comparably to HBM4. 
Thus, even without channel expansion, both designs deliver comparable performance while reducing C/A pin requirements and simplifying MC design.

\noindent
\textbf{DeepSeek.}
Second, \emph{\name is more effective than \rome, particularly under token-level selection, where it maintains high performance despite increasing sparsity.} 

Table~\ref{tbl:overfetch} shows the overfetch ratios of \rome and \name.
We focused on DeepSeek and Llama (page) because overfetch is negligible in Llama (sliding) and in the FFN layer due to their predominantly sequential access patterns. 
DeepSeek's per-token $KV$-cache size (576\,B~\cite{arxiv-2025-deepseekv3.2}) is smaller than \rome's 4\,KB access granularity.
As the context length increases from 8K to 32K and 128K, fewer selected tokens reside within each 4\,KB transfer, causing \rome's overfetch ratio to rise from 1.06 to 1.14 and 1.18, respectively.
In contrast, although DeepSeek's per-token $KV$-cache size is not an exact integer multiple of 128\,B, the extra data \name transfers to satisfy alignment requriements account for only a small fraction of overall traffic, so overfetch remains near-zero.
The resulting performance gap becomes more pronounced at larger batch sizes, where request-specific $KV$-cache accesses make core-attention a larger fraction of the total decode time.

\begin{table}[t]
\centering
\caption{Distribution of disjoint ranges per accessed 4\,KB VBA row under DeepSeek.}
\vspace{-0.05in}
\label{tab:range}
\begin{tabular}{l|rrrr}
\toprule
Context length & 1 range & 2 ranges & 3 ranges & 4 ranges \\
\midrule
8K   & 41.3\% & 44.5\% & 13.5\% & 0.7\% \\
32K  & 83.6\% & 15.4\% &  1.0\% & 0.0\%   \\
128K & 95.8\% &  4.1\% &  0.1\% & 0.0\%   \\
\bottomrule
\end{tabular}
\vspace{-0.1in}
\end{table}

We examine the frequency of disjoint ranges within an accessed 4\,KB VBA row (Table~\ref{tab:range}) and their impact on $KV$-cache access performance.
We focus on DeepSeek because it exhibits the highest frequency of disjoint ranges among the evaluated workloads.
An accessed row containing $R$ disjoint ranges generates $R$ separate CLA commands and, under \name's close-page operation, $R$ activation/precharge sequences. 
Thus, the command-level overhead increases directly with the range count. 
Its execution-time impact, however, is not determined by the range count alone, as it also depends on the size of each range and the extent to which accesses to independent banks can overlap.

To measure the resulting system-level overhead under the observed range sizes and placements, we compare \name against an otherwise identical 37-channel open-page reference that retains an activated row while accessing its disjoint ranges.
Single-range rows account for 41.3\% of accessed rows at a context length of 8K and 95.8\% at 128K.  
At a batch size of 512, where disjoint ranges have their largest impact, \name's $KV$-cache read time is 11.7\% longer than that of the open-page reference at 8K, but the gap decreases to 1.0\% at 128K. 
Although the repeated close-page sequences increase row activations by 73.6\% at 8K, they increase execution time by only 11.7\%, indicating that the additional activation latency mostly overlaps with concurrent accesses to independent banks.

\noindent
\textbf{Llama (page).}
Third, \emph{\name outperforms \rome under page-level sparse attention as well}.
In Llama, the head dimension is 128 and the number of $KV$ heads is 8. 
With a TP degree of 8, each device accesses 256\,B for $K$ and 256\,B for $V$ per token, for a total $KV$-cache footprint of 512\,B per token.
Because $K$ and $V$ are stored in separate contiguous arrays, the relevant access unit for Llama is 256\,B.
Pages containing 4, 8, and 16 tokens have sizes of 1\,KB, 2\,KB, and 4\,KB, respectively.
Because \name uses column-selective accesses for partial rows, it avoids overfetch across all three page sizes.
In contrast, \rome always transfers a full 4\,KB row, yielding overfetch ratios of 1.16 and 1.06 for the 4-token and 8-token pages, respectively.
Overfetch disappears only when the 16-token page fills the entire row.
Therefore, \name effectively minimizes such spatial fragmentation across all page configurations and sustains consistently high throughput.

\begin{table}[t]
\caption{The end-to-end overfetch ratio of \rome and \name. 
}
\label{tbl:overfetch}
\centering
\footnotesize
\setlength{\tabcolsep}{4pt}
\begin{tabular}{l|ccc|ccc}
\toprule
& \multicolumn{3}{c|}{\makecell{\textbf{DeepSeek} \\ (context $L$)}}
& \multicolumn{3}{c}{\makecell{\textbf{Llama (page)} \\ (tokens/page, \# of pages)}} \\
& 8K & 32K & 128K & (4, 512) & (8, 256) & (16, 128) \\
\midrule
\rome
& \cellcolor{of2!80}1.06 & \cellcolor{of3!80}1.14 & \cellcolor{of4!90}1.18
& \cellcolor{of4!90}1.16 & \cellcolor{of2!80}1.06 & \cellcolor{of1}1.00 \\
\name
& \cellcolor{of1}1.00 & \cellcolor{of1}1.00 & \cellcolor{of1}1.01
& \cellcolor{of1}1.00 & \cellcolor{of1}1.00 & \cellcolor{of1}1.00 \\
\bottomrule
\end{tabular}
\vspace{-0.08in}
\end{table}

\noindent
\textbf{Llama (sliding) \& FFN.}
Last, \emph{under sliding-window attention, both \name and \rome achieve similar performance because the access stream remains large and sequential,}
as also discussed in prior work~\cite{hpca-2026-rome}. 
Because sliding-window attention accesses contiguous $KV$-cache regions, both designs effectively exploit bulk transfers.
A similar trend appears in the FFN layer.
The benefit of \name's selective transfer is limited because the layer mostly issues bulk sequential accesses.
Thus, \rome and \name show the same gains over the baseline, improving FFN performance by 13.2\% on average.

Overall, \name's benefit over \rome depends on spatial locality: it reduces overfetch for sub-row token-level and smaller-page accesses, but does not reduce overfetch or improve performance when a selected page fills a 4\,KB row.

\noindent
\textbf{\name vs. \cihbm.}
\name consistently achieves lower TPOT than \cihbm: 0.6--1.6\% for DeepSeek (averaged across batch sizes at each context length) and 1.8--1.9\% for Llama (page) and Llama (sliding).
The layer breakdown reveals a trade-off between core-attention and the bulk \fcattn and FFN layers. 
For DeepSeek, \cihbm reduces core-attention time by 26.8\%, 10.6\%, and 3.7\% at 8K, 32K, and 128K, respectively, because disjoint ranges increase \name's access overhead. 
In contrast, \name reduces \fcattn and FFN time by 2.9\% and 2.0\%, respectively. 
In the evaluated sparse-attention models, these layers account for a larger share of TPOT than core-attention; thus, their gains outweigh \name's core-attention penalty. 
Llama shows a similar overall trade-off: \name's lower \fcattn and FFN times outweigh the small absolute differences in core-attention time.

\subsection{Area \& Energy}
\label{subsec:6_3_area_energy}

We implemented the CGs of \rome, \cihbm, and \name in Verilog and synthesized them using Synopsys Design Compiler with a 7\,nm process technology~\cite{asap-7nm} to estimate area and energy. 
This is a conservative assumption because the HBM4 logic die reported in \cite{isscc-2026-hbm4} uses a 4\,nm process.

\noindent
\textbf{Area.}
The \rome, \cihbm, and \name CGs occupy 1,376\,$\mu m^2$, 1,860\,$\mu m^2$ and 1,611\,$\mu m^2$ per channel, corresponding to a total area of 0.051\,$mm^2$, 0.067\,$mm^2$, and 0.060\,$mm^2$, respectively. 
Although \name and \cihbm introduce additional complexity compared to \rome, the overall area overhead remains negligible, accounting for less than 0.1\% of the HBM4 logic die~\cite{isscc-2026-hbm4}.

\begin{figure}[!tb]
  \center
  \includegraphics[width=0.9\columnwidth]{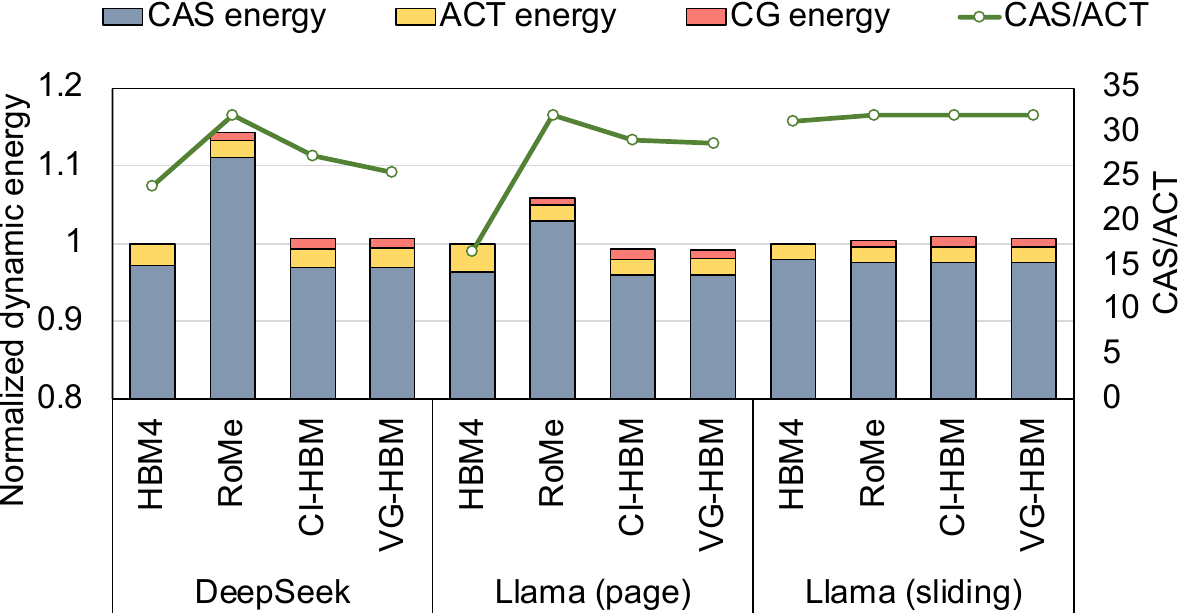}
  \vspace{-0.05in}
  \caption{Dynamic energy (\cascmd, \actcmd, and CG breakdown) and \cascmd/\actcmd ratios for the baseline, \rome, \cihbm, and \name under three different sparse attention mechanisms.}
  \label{fig:energy}
  \vspace{-0.12in}
\end{figure}

\noindent
\textbf{Energy.}
We model dynamic memory-system energy by combining command counts obtained from Ramulator 2~\cite{arxiv-2023-ramulator2} with the component-level HBM4 energy values reported in prior work~\cite{isca-2025-fbbank}. 
Specifically, we account for \actcmd energy and the data-movement energy associated with \rdcmd/\wrcmd commands within HBM and across the I/O interface. 
We estimate CG switching energy using our synthesized RTL implementation. 
We exclude static energy because detailed HBM4 power parameters for these components are not publicly available. 
For each workload, we average the component energies across all evaluated configurations and normalize them to the corresponding average dynamic energy of baseline HBM4 (Figure~\ref{fig:energy}). 
We also report the \cascmd/\actcmd ratio, defined as the total number of \rdcmd and \wrcmd commands divided by the number of \actcmd commands, to characterize row-buffer locality.

On average, the dynamic energy consumption of both \cihbm and \name is within 1\% of HBM4's across the evaluated workloads.
CG switching contributes 1.0--1.4\% of total energy and is partly offset by lower activation and CAS energy. 
This activation-energy reduction primarily comes from address mapping (Figure~\ref{fig:mapping}): unlike HBM4, which interleaves consecutive 32\,B cache lines across channels, \rome, \cihbm, and \name place each 4\,KB page within a single channel and VBA row. 
This mapping increases the \cascmd/\actcmd ratio and reduces activations. 
However, because \rdcmd/\wrcmd-related data movement accounts for 96.3--98.0\% of HBM4 dynamic energy, the activation-energy savings have only a modest effect on total energy.

By comparison, \rome consumes 14.3\%, 5.9\%, and 0.4\% more dynamic energy than HBM4 on average for DeepSeek, Llama (page), and Llama (sliding), respectively. 
Its overhead tracks overfetch: for DeepSeek, it rises from 1.4\% at a batch size of 32 and a context length of 8K to 36.7\% at a batch size of 512 and a context length of 128K; for Llama (page), it ranges from 1.3\% below to 14.4\% above HBM4, depending on page size. 
In contrast, \cihbm and \name each stay within 1\% of HBM4 across these workloads. 
All three designs show little energy variation under sliding-window attention, whose accesses remain sequential.

\subsection{Is Any Alternative Better?}
\label{subsec:6_3_explore}

\begin{figure}[!tb]
  \center
  \includegraphics[width=0.96\columnwidth]{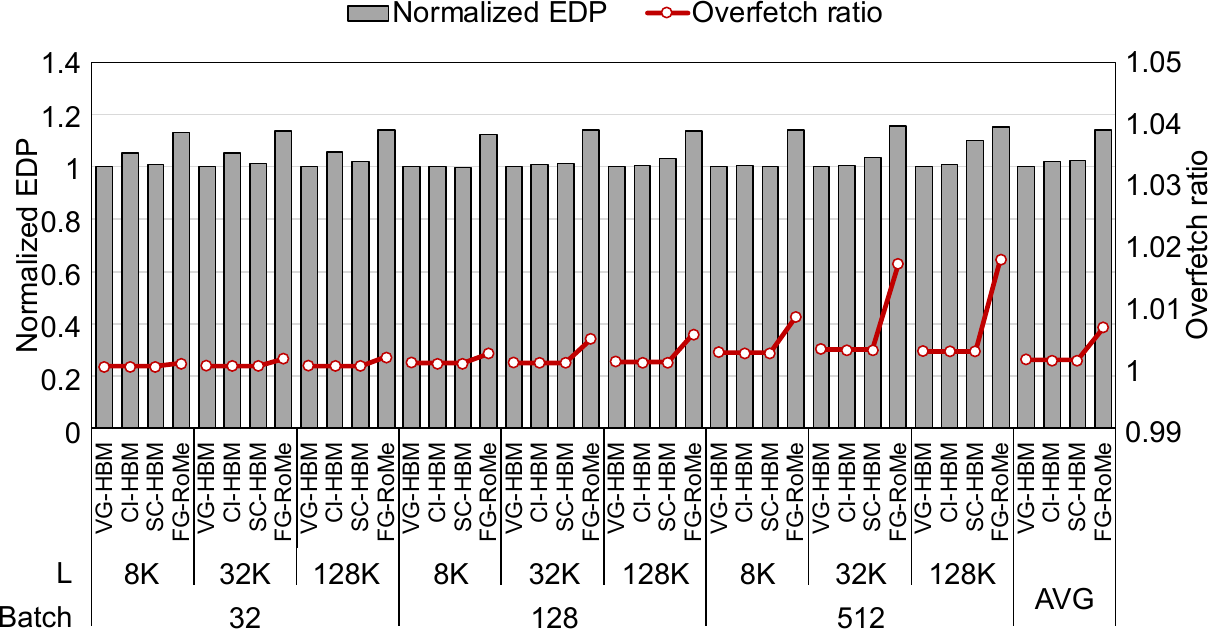}
  \vspace{-0.05in}
  \caption{EDP and overfetch ratio of \name, \cihbm, \schbm, and \fgrome under DeepSeek, with EDP normalized to \name and overfetch ratio relative to baseline HBM4.}
  \label{fig:explore}
  \vspace{-0.05in}
\end{figure}

We compare the overfetch ratio and energy--delay product (EDP) of \name, \cihbm, \schbm, and \fgrome under DeepSeek (Figure~\ref{fig:explore}).
The overfetch ratio represents the amount of data transferred relative to baseline HBM4, whereas EDP is normalized to \name.
For \name, \cihbm, and \schbm, overfetch remains negligible because their accesses are composed of 128\,B columns, with only a slight increase at larger batch sizes and context lengths.
\fgrome incurs higher overfetch because its fixed 512\,B granularity transfers unused data under sparse accesses.

At a batch size of 32, \cihbm increases (worsens) EDP by 5.2--5.7\% over \name, compared with only 0.8--1.9\% for \schbm, because its 4\,KB channel interleaving limits channel utilization for small core-attention requests, whereas \schbm distributes 128\,B regions across lockstep channels. 
As batch size grows, greater core-attention traffic mitigates this underutilization, keeping \cihbm's EDP within 1.1\% of \name's. 
Meanwhile, \schbm's 128\,B interleaving scatters sparse token accesses and reduces row-buffer locality, while \cihbm keeps each 4\,KB VBA row within one channel. 
This locality advantage matters more as core-attention becomes a larger share of TPOT, allowing \cihbm to achieve 8.3\% lower EDP than \schbm at a batch size of 512 and a sequence length of 128K.

Finally, \fgrome increases EDP by 14.0\% on average because its fixed 512\,B granularity incurs both overfetch and repeated row activations for larger contiguous transfers. 
Overall, \name best navigates the trade-offs among the alternative designs, achieving the lowest average EDP across the evaluated configurations.

\section{Discussion}
\label{sec:8_discussion}

\noindent
\textbf{ECC under dynamic access granularity.}
An HBM4-based memory system uses both on-die and system-level ECC~\cite{jedec-2025-hbm4}. 
\name leaves on-die ECC unaffected: its CG issues conventional 32\,B column transfers, so the DRAM die and its internal protection remain unchanged. 
System-level ECC is more challenging because parity must be computed and stored for a known data unit~\cite{tc-2019-configecc}, while sparse attention determines transfer granularity at runtime. 
Reorganizing parity per request would add execution overhead.

The 128\,B minimum CLA granularity provides a fixed ECC unit independent of transfer size, because every CLA transfers an integer number of 128\,B units. 
HBM4 allows 2\,B of system-level ECC per 32\,B block~\cite{jedec-2025-hbm4}; aggregating four blocks provides 8\,B per 128\,B, enough for an RS(131,128) code over 8-bit symbols. 
Its 3\,B of parity enables single-symbol correction and double-symbol detection, leaving 5\,B for reliability metadata~\cite{sc-2012-mage} or allowing redundant ECC pins to serve other interface purposes~\cite{hpca-2026-aspa}. 
Thus, \name's minimum granularity preserves protection while enabling stronger ECC.

\noindent
\textbf{Applicability beyond sparse attention.}
\name can also serve workloads with variable-sized contiguous accesses. 
Recommendation models, for example, use embedding vectors corresponding to roughly 128--256\,B contiguous regions in representative DLRM configurations~\cite{arxiv-2019-dlrm,dac-2024-updlrm,crs-2022-torchrec}. 
Activation-sparse inference similarly allows dynamically unused weight columns to be omitted~\cite{arxiv-2023-relustrike,arxiv-2025-masking,arxiv-2025-teal}, creating another opportunity for selective sub-row transfers.

\noindent
\textbf{Sparse attention paradigms: selection vs. eviction.} \name targets selection-based sparse attention, which retains the full $KV$ cache in memory and dynamically selects tokens during decoding.
In contrast, eviction-based policies permanently discard purportedly unimportant tokens~\cite{nips-2023-scissor,arxiv-2024-fastgen,arxiv-2025-phkv,nips-2023-h2o}.
By compacting the remaining tokens into contiguous memory regions, eviction mechanisms artificially restore strong spatial locality, which naturally favors coarse-grained systems like \rome.
However, this restored locality comes at the cost of irreversible information loss.
\name provides the memory-system flexibility required for selection-based models, preserving the entire context without sacrificing hardware efficiency.

\noindent
\textbf{Physical implementation considerations.}
The 37-channel configuration is an architectural upper bound, not a floorplan-validated implementation, because 37 channels do not map evenly across the HBM4 DRAM dies. 
Each added channel also requires additional DRAM arrays and peripheral circuitry, TSVs, and PHY resources, increasing die area. 
Under a first-order linear-scaling estimate, 37 channels require 15.6\% more channel-proportional resources than 32 channels. 
More regular options include using a 36-channel organization with nine channels per die, as in \rome~\cite{hpca-2026-rome}, which requires an estimated 12.5\% more such resources, or retaining 32 channels and reallocating saved C/A pins to widen the DQ interface. 
For example, distributing 512 pins across 64 PCs yields 40 DQ pins per PC, so a 32\,B transfer corresponds to 6.4 beats and does not align with an integer burst length. 
This option would require co-designing the burst length and access granularity, as well as the DRAM data path and PHY.

\section{Related work}
\label{sec:9_related_work}

\noindent
\textbf{Selective data fetching.}
Prior work has explored reducing memory overfetch by enabling fine-grained or selective data retrieval within DRAM.
Fine-grained approaches reduce overfetch by lowering the access granularity. 
For example, DRAM is partitioned into smaller units at different levels, ranging from ranks to DRAM rows, enabling each access to activate and transfer a small subset of data, thereby reducing overfetch and unnecessary activation energy~\cite{micro-2017-fgdram, isca-2025-fbbank, isca-2014-half-dram, sc-2014-microbank, dynamic-2021-CF, threaded-2006-ICCD, instruction-2010-IEEE_MICRO, micro-2008-minirank, cal-2008-multicore-DIMM, isca-2012-dyanmic-granularity, hpca-2017-subchannel, islpled-2017-enabling-efficient-finegrained}. 
However, they operate at a fixed fine granularity and incur higher C/A overhead.
Selective data retrieval, by contrast, reduces overfetch by fetching only the data required by each access pattern~\cite{micro-2015-gsdram, taco-2024-sectored-dram, hpca-2025-piccolo, ia3-2011-tanabe}.
Examples include gather-scatter translation in DRAM~\cite{micro-2015-gsdram}, sub-cache-line selective transfer~\cite{taco-2024-sectored-dram}, in-memory scatter-gather support~\cite{hpca-2025-piccolo}, adaptive granularity memory systems that adjust access granularity~\cite{isca-2011-adaptive-granularity}, and MC-side gather logic based on scatter/gather style~\cite{isca-2004-imagine,ieeemicro-2003-vectorprocessor,2025-quantative} data access~\cite{ia3-2011-tanabe}
While effective for general irregular workloads, these designs typically expose fine-grained selection metadata, modify the DRAM organization, or rely on MC-side gather mechanisms. 
In contrast, \name preserves a compact row-level command abstraction while supporting locality-adaptive contiguous ranges.

\noindent
\textbf{Hardware acceleration for sparse attention.}
Recent hardware proposals address sparse attention bottlenecks using specialized execution substrates.
STARC~\cite{asplos-2026-starc} remaps and clusters $KV$ entries on Processing-In-Memory (PIM) systems to improve bank-level locality.
SADIMM~\cite{tc-2024-sadimm} and CPSAA~\cite{tcad-2024-cpsaa} propose Near-Memory Processing (NMP) and ReRAM crossbar PIM architectures, respectively.
H$^2$EAL~\cite{ICCAD-2025-h2eal} exploits 3D hybrid-bonding.
In contrast to these paradigm shifts that embed compute near or within memory, \name tackles the problem at the main-memory interface.
It enables adaptive access granularity while preserving commodity DRAM dies and a conventional accelerator memory hierarchy, offering a highly compatible evolutionary path.

\section{Conclusion}
\label{sec:10_conclusion}

Modern LLM inference exhibits a hybrid spatial locality spectrum---combining bulk sequential weight transfers and sparse $KV$-cache accesses---that exposes a fundamental flaw in fixed-granularity memory interfaces: fine-grained designs incur high C/A pin and scheduling overheads, whereas coarse-grained designs suffer from severe data overfetch and energy waste.
To break this trade-off, we proposed \name, a variable-granularity HBM architecture that pairs column-level selectivity with a compact row-level command interface.
By dynamically adjusting transfer sizes from 128\,B to 4\,KB via range-based column accesses, \name nearly eliminates data overfetch while retaining a minimal 2-pin C/A interface and expanded peak bandwidth.
Across token-, page-, and window-level sparse attention mechanisms, \name improves end-to-end decode performance by 8.7--14.1\% over an HBM4 baseline while maintaining baseline-equivalent memory energy and incurring less than 0.1\% logic-die area overhead, proving that adapting memory granularity to workload locality is essential for scaling modern LLM inference.

\section*{Acknowledgment}
\label{sec:acknowledgment}

This research was in part supported by Institute of Information \& communications Technology Planning \& Evaluation (IITP) grant funded by the Korea government (MSIT) [RS-2023-00256081, RS-2024-00402898, RS-2026-25549926].
The EDA tool was supported by the IC Design Education Center (IDEC), Korea.
Jung Ho Ahn is the corresponding author.

\balance
\bibliographystyle{IEEEtranS}
\bibliography{refs}

\appendix[AI Use]
{
In accordance with the IEEE Publication Services and Products Board Operations Manual §8.2.1.B.10, we disclose that AI systems (ChatGPT, Codex, and Claude) were used in the preparation of this article. 
They assisted 
with the experimental work reported in \S\ref{sec:6_evaluation}, including code modification, experimental runs, and data analysis. 
All research contributions, including the architectural design, the analytical models, and the interpretation of results, are the authors' own. 
The authors reviewed and verified all AI-assisted output before inclusion.
}

\end{document}